\pdfoutput=1
\documentclass[11pt,a4paper]{article}
\usepackage[margin=25mm]{geometry}
\usepackage{amsmath,amssymb}
\usepackage{graphicx}
\usepackage{booktabs,array,longtable}
\usepackage[numbers,sort&compress]{natbib}
\usepackage[hidelinks]{hyperref}
\usepackage{placeins}
\usepackage[font=small]{caption}
\newcommand{\truncnote}{the levels $N^+=33$--35 of the homonuclear ions, whose frame-transformation runs end at $N=35$, lack the total angular momenta $N=36$--38 of the frame transformation and are too low at all $T_e$}
\newcommand{\scopeshort}{the DR of the levels $N^+\ge1$ of the homonuclear ions is on the cell-averaged energy grid at $T_e\le1$~eV only for the levels of section~\ref{sec:numerics} (218 of the 402 levels of H$_2^+$); the levels $N^+=0$ with thresholds above 0.6~eV (57, 62 and 73\% of the Franck--Condon population of H$_2^+$, D$_2^+$ and T$_2^+$), the DE and the transitions are on a point grid; the heteronuclear ions are rotationally adiabatic at all collision energies}
\newcommand{\notcompared}{Two further measurements of H$_2^+$ are compared with the cross sections of $N^+=0$ of the record. Zhaunerchyk et al.~\cite{Zhaunerchyk2007} give DR rate coefficients of para-H$_2^+$($v=0$--3) at a detuning energy of zero, without a measured rotational population. With an assumed transverse electron temperature of 2~meV the ratio of the model for $N^+=0$ to their values for $v=1$, 2 and 3 scatters over 0.40--31: near zero energy the DR of a single level is set by the energies of the resonances, which this model does not predict. Abdellahi El Ghazaly et al.~\cite{ElGhazaly2004} measured the production of H$^+$ from an H$_2^+$ beam whose vibrational population they determined. For this population the composite DE ($N^+=0$) is 0.99--1.61 times their cross sections at 5--15~eV (median 1.34; uncertainties of the points 11--31\%) and 1.17 and 1.03 times at 20 and 30~eV, an excess like that over the hot beam of Andersen et al.\ for the population truncated at $v\le12$ (table~\ref{tab:validation}). The population of their D$_2^+$ beam was not measured, so that the ratio of the DE of D$_2^+$ to that of H$_2^+$ is not tested. The rate coefficients of superelastic collisions of stored H$_2^+$ ($v=0$--5) of Krohn et al.~\cite{Krohn2000}, at collision energies below the range of our data, are not compared.}
\newcommand{\notcomparedconcl}{Two further measurements of H$_2^+$ were compared (section~\ref{sec:valsum}): the model does not reproduce the DR rate coefficients of para-H$_2^+$($v=1$--3) measured at a detuning energy of zero~\cite{Zhaunerchyk2007}, and the composite DE is 0.99--1.61 times the production of H$^+$ measured at 5--15~eV for a beam with a measured vibrational population~\cite{ElGhazaly2004}; the DE of D$_2^+$ relative to that of H$_2^+$ is not tested.}
\newcommand{\ftnote}{The frame transformation holds every bound level of H$_2^+$, D$_2^+$ and T$_2^+$}

\title{Dissociative recombination and excitation of H$_2^+$ and its isotopologues by multichannel quantum-defect theory}
\author{Seiki Saito\\ \small Graduate School of Science and Engineering, Yamagata University, Yonezawa, Japan\\ \small ORCID: \href{https://orcid.org/0000-0002-0332-8189}{0000-0002-0332-8189}\\ \small E-mail: saitos@yz.yamagata-u.ac.jp (corresponding author)}
\date{}

\begin{document}
\maketitle

\begin{abstract}
We report model rate coefficients and cross sections for dissociative recombination (DR) and dissociative excitation (DE) of H$_2^+$, HD$^+$, HT$^+$, D$_2^+$, DT$^+$ and T$_2^+$, with two-step multichannel quantum-defect theory and R-matrix input for vibrational levels $v$ bound in a box of 20 Bohr radii and rotational quantum numbers $N^+\le35$. A composite DE joins resonant and direct excitation. Below 1.1~eV the change of the rotational level in the collision is included, by a frame transformation, only for the homonuclear ions; for the heteronuclear ions it is neglected. The absolute DR of vibrationally excited ions is not validated: for hot H$_2^+$ the model lies between storage-ring data and the cross section recommended from older beam data, whose rate coefficients differ by factors of 2.8--2.9 at electron temperatures $T_e=0.3$--1~eV. The composite DE is 1.23--1.72 times that measured for hot H$_2^+$. The internuclear distance beyond which the coupling of the main resonance is set to zero was chosen after comparison with HD$^+$($v=0$) storage-ring data. Changing one input at a time changes the averaged DR of H$_2^+$ at $T_e\le1$~eV by at most 41\%, but that of its single levels $v\le8$ by up to a factor of 2.4, and that of $v=0$ of T$_2^+$ by about 7. The data are level-resolved input for collisional--radiative models.
\end{abstract}


\section{Introduction}
In the edge and divertor plasmas of magnetic fusion devices, molecular ions formed by ionization and by charge exchange between protons and vibrationally excited molecules recombine dissociatively, and the resulting molecule-activated recombination (MAR) can compete with electron--ion recombination~\cite{Krasheninnikov1997}. Collisional--radiative models~\cite{Sawada1995,WuenderlichFantz2016,Wuenderlich2020} and the compilations used in edge codes~\cite{Janev2003} need rate coefficients of dissociative recombination (DR) and dissociative excitation (DE) for every vibrational level $v$ and, for deuterium--tritium plasmas, for every isotopologue. EIRENE, a Monte Carlo code for the neutral particles in such plasmas with its own collections of rate coefficients (HYDHEL and AMJUEL), uses in its default molecular model those of H$_2^+$ for all isotopologues~\cite{EIRENEmanual,AMJUEL,Verhaegh2023}.

DR has been reviewed in~\cite{LarssonOrel2008,FlorescuMitchell2006}. Takagi computed DR and DE of H$_2^+$, HD$^+$ and D$_2^+$ for most vibrational levels at 0.2--10~eV~\cite{Takagi2002}, after an earlier calculation of the DR of these three ions by slow electrons~\cite{Nakashima1987}; other multichannel quantum-defect theory (MQDT) calculations treat low vibrational levels~\cite{Chakrabarti2013,Stroe2009,StroePLA2009,Stroe2011,DucaFifirig2010,StroeAPID2008,Schneider1994} and rotation~\cite{Takagi1993,Motapon2008,EpeeEpee2016,Motapon2014,EpeeEpee2022,Hassaine2025,WaffeuTamo2011}, and convergent close coupling (CCC) gives the non-resonant dissociation as a function of the vibrational level~\cite{Zammit2013,Zammit2014,Scarlett2017}. Storage-ring data exist for HD$^+$($v=0$)~\cite{Stromholm1995,Tanabe1995,WaffeuTamo2011,AlKhalili2003,Zajfman1995,Shafir2009}, for HD$^+$ in selected vibrational levels $v\le7$~\cite{Amitay1998,Amitay1999}, for vibrationally hot H$_2^+$~\cite{Andersen1997,vanderZande1996}, for the vibrational relaxation of stored H$_2^+$ in superelastic collisions~\cite{Krohn2000} and for H$_2^+$ from a cold source up to 0.4~eV, resolved in $v=0$--3 near zero energy~\cite{Zhaunerchyk2007}; absolute cross sections for the production of H$^+$ and D$^+$ from H$_2^+$ and D$_2^+$, with a measured vibrational population for H$_2^+$, were obtained in crossed beams~\cite{ElGhazaly2004}. The DR of D$_2^+$ was measured with assumed or inferred populations~\cite{PeartDolder1973,Larsson1994}, and we know of no measurement for the tritium-bearing ions.

We give model values for all six ions and all vibrational levels but the highest one or two, computed from one electronic input with the two-step MQDT of Giusti~\cite{Giusti1980}, in a form close to that of Takagi~\cite{Takagi2002} (the differences are named in section~\ref{sec:fciso}). For the tritium-bearing ions earlier MQDT calculations give DR and DE cross sections of T$_2^+$ for $v=0$--2 at 2--12~eV~\cite{Stroe2009}, the DR and DE of T$_2^+$ and DT$^+$ for $v=0$~\cite{TakagiTashiro2011} and DR rate coefficients of DT$^+$ for $v=0$--3~\cite{StroeAPID2008} (see also~\cite{StroePLA2009,DucaFifirig2010}). What the present data add is the rate coefficients of nearly all vibrational levels of all six ions, over the temperature range of the data, from one electronic input; the rotation is not treated alike in all six (section~\ref{sec:rot}). They further differ from the earlier work in the rotational levels $N^+\le35$ ($N^+$ is the rotational quantum number of the ion, its total angular momentum excluding electron spin) with a frame transformation below 1.1~eV for the homonuclear ions, an electronic input revised with Feshbach-projection and R-matrix calculations, an orthonormal box representation of the nuclear continuum and, as a sensitivity test, outgoing waves for its closed part, and a composite DE that adds the direct excitation from R-matrix and close-coupling calculations. The comparisons with experiment are collected in section~\ref{sec:valsum}, the uncertainties in section~\ref{sec:uncert} and the limits of the data and their use in section~\ref{sec:guide}. The data are used in the collisional--radiative model of the companion paper~\cite{Paper2}. Atomic units are used unless stated otherwise.
\section{Model}\label{sec:theory}
We calculate the cross sections of DR and of DE through the resonances with a two-step MQDT and average them over a Maxwellian distribution to obtain the rate coefficients; the direct excitation is added to the DE in section~\ref{sec:recde}. This section describes in turn the method (section~\ref{sec:mqdt}), the electronic input (section~\ref{sec:input}), the nuclear motion and the rotation (section~\ref{sec:rot}), the products and the energy grid (section~\ref{sec:numerics}) and the two models of the closed nuclear continuum (section~\ref{sec:twomodels}).

Table~\ref{tab:status} lists which elements are computed, which were chosen after a comparison with data and which we set ourselves because neither the calculation nor data determine them. One approximation limits the model in several places: each symmetry couples to a single ionization partial wave, because the widths of the doubly excited states, which we take from the tables of Tennyson~\cite{Tennyson1996} (section~\ref{sec:input}), are totals that are not resolved by partial wave. We use the following terms. Model values are results of the calculation; they are given for two models of the closed nuclear continuum, called the reflecting-box model and the outgoing-wave model (section~\ref{sec:twomodels}), and the data and the figures show the reflecting-box model unless the other is named. A level without further specification is a vibrational and rotational level of the ion, given by the vibrational quantum number $v$ and the rotational quantum number $N^+$. We call the tables of rate coefficients of the single levels, which are supplied as data with this article, the data tables. The reference value of the Franck--Condon-averaged DR is the one quantity anchored to the experiments; one of its two factors is continued with the model outside the measured range (section~\ref{sec:eval}). What we call the composite DE is our construction from MQDT, R-matrix and close-coupling results (section~\ref{sec:recde}).

\subsection{Two-step MQDT}\label{sec:mqdt}
For each electronic symmetry and total energy $E$, a reactance matrix $\mathcal{K}$ couples the ionization channels built on the vibrational levels of the $1s\sigma_g$ core, the dissociative channels of the doubly excited states (Q1, converging to the $2p\sigma_u$ core, and Q2, converging to the $2p\pi_u$ core) and the electronic continua built on the $2p\sigma_u$ core~\cite{Giusti1980}. $\mathcal{K}$ is a matrix in the vibronic basis, so that its eigenvectors $U$ and eigenphases $\eta_\alpha$ ($\mathcal{K}U=U\tan\eta$) do not depend on the internuclear distance $R$; the eigenchannels $\alpha$ are transformed to the ionization channels $a$, $a'$ by
\begin{equation}\label{eq:F}
\mathcal{F}^{c}_{a\alpha}=\sum_{a'}\langle B_a|\cos[\pi\mu(R)+\eta_\alpha]|B_{a'}\rangle U_{a'\alpha},\qquad
\mathcal{F}^{s}_{a\alpha}=\sum_{a'}\langle B_a|\sin[\pi\mu(R)+\eta_\alpha]|B_{a'}\rangle U_{a'\alpha},
\end{equation}
and, for a channel $d$ without vibrational wave functions (a dissociative state or the continuum of the $2p\sigma_u$ core), $\mathcal{F}^{c}_{d\alpha}=U_{d\alpha}\cos\eta_\alpha$ and $\mathcal{F}^{s}_{d\alpha}=U_{d\alpha}\sin\eta_\alpha$ (the superscripts $c$ and $s$ stand for cosine and sine). Here $\mu(R)$ is the quantum defect and $B_a(R)$ are the vibrational wave functions of the $1s\sigma_g$ core: the bound levels and the nuclear continuum, represented by the orthonormal eigenfunctions of the same finite-difference Hamiltonian in a box $R\le20~a_0$ ($a_0$ is the Bohr radius). The reaction matrix $\mathcal{R}=\mathcal{F}^{s}(\mathcal{F}^{c})^{-1}$, symmetrized~\cite{Takagi1993}, gives, after elimination of the closed channels,
\begin{equation}\label{eq:elim}
K=\mathcal{R}_{oo}-\mathcal{R}_{oc}\,(\mathcal{R}_{cc}+\tan\pi\nu)^{-1}\,\mathcal{R}_{co},
\end{equation}
where the subscripts $o$ and $c$ denote the open and the closed channels, whose thresholds lie below and above $E$ ($\mathcal{R}_{oc}$ is the block of $\mathcal{R}$ that connects the two), $K$ is the reactance matrix between the open channels, and $\nu$ is the diagonal matrix of the effective quantum numbers $\nu_j=[2(E_j-E)]^{-1/2}$ of the closed channels $j$ with thresholds $E_j$~\cite{Seaton1983,Takagi1993}. The matrix $K$ is thus obtained from $\mathcal{K}$ in four steps. (i) The matrix $\mathcal{K}$, which describes the interaction between all channels, open and closed, is diagonalized; this gives $U$ and $\eta_\alpha$. (ii) Equation~(\ref{eq:F}) gives $\mathcal{F}^{c}$ and $\mathcal{F}^{s}$ from $U$, $\eta_\alpha$ and the quantum defect $\mu(R)$. (iii) These two matrices give $\mathcal{R}$, which still contains all channels. (iv) Equation~(\ref{eq:elim}) eliminates the closed channels from $\mathcal{R}$, which leaves $K$. If the quantum defect were zero, $\mathcal{R}$ would be equal to $\mathcal{K}$; if in addition there were no closed channels, $K$ would be equal to $\mathcal{K}$. The box states of the nuclear continuum above $E$ are closed ionization channels like the bound levels above $E$, each with its own $\nu_j$; those below $E$ are the DE channels. The cross section from the initial level $v$ into the open channel $f$ is $(\pi/k^2)\rho|\mathbf{S}_{fv}|^2$, with $k$ the wave number of the incident electron, the scattering matrix $\mathbf{S}=(1+\mathrm{i}K)(1-\mathrm{i}K)^{-1}$ and the statistical factor $\rho=(2S+1)(2-\delta_{\Lambda0})/4$ of the symmetry with total spin $S$ and projection $\Lambda$ of the electronic angular momentum on the axis (spin weight and, for $\Lambda>0$, the two projections $\pm\Lambda$). With the eigenvalues of $\mathcal{K}$ defined as $\tan\eta$ in equation~(\ref{eq:F}), the matrix $\mathcal{K}$ is $-\pi$ times the electronic interaction $V$ to second order, $\mathcal{K}=-\pi(V+V\,\mathrm{P}G_0\,V)$~\cite{Giusti1980} ($G_0$, Green's function without $V$; $\mathrm{P}$, principal value). The coupling to a dissociative state $d$ is $\mathcal{K}_{ad}=-\pi\int B_aV_dF^d_E\,dR$ with $V_d=(\Gamma_d/2\pi)^{1/2}$, where $F^d_E$ is the nuclear continuum wave function of the state $d$ at the energy $E$ and $\Gamma_d$ the autoionization width of this state (section~\ref{sec:input}), and the second-order term
\begin{equation}\label{eq:offshell}
\mathcal{K}_{aa'}=-\pi\sum_d\left[\mathrm{P}\!\!\int dE'\,\frac{\mathcal{V}^d_a(E')\mathcal{V}^d_{a'}(E')}{E-E'}+\sum_b\frac{\mathcal{V}^d_{a,b}\mathcal{V}^d_{a',b}}{E-E_b}\right],\qquad \mathcal{V}^d_a(E')=\int B_aV_dF^d_{E'}\,dR,
\end{equation}
runs over all dissociative states and, for each, over the complete set of nuclear states on its potential curve~\cite{Ngassam2003,Chakrabarti2013}: the continuum and, where the curve has a well, its bound states $\phi_b$ of energy $E_b$ ($\mathcal{V}^d_{a,b}=\int B_aV_d\phi_b\,dR$). The term is included in the block of the $1s\sigma_g$-core channels; the couplings that involve the $2p\sigma_u$-core continua enter to first order only: the second-order blocks through the Q2 states that connect these continua with the $1s\sigma_g$-core channels and with each other are not included (for $N^+=0$ of H$_2^+$, where they were evaluated, they are smaller than the other variations within the model, section~\ref{sec:uncert}). The sign of the first-order elements of a Q1 state can be absorbed in the phases of the channel functions. A Q2 state couples both to the $1s\sigma_g$ channels and to the $2p\sigma_u$-core continua, which the coupling $K_{bu}$ (below) connects, so that the relative sign of its two couplings cannot be absorbed; the widths give only the magnitudes, and the relative sign $+1$ is a choice of the model without further basis. With the other sign, in the rotationally adiabatic calculation (section~\ref{sec:rot}) for total angular momentum $N=0$ of H$_2^+$ (19 levels, electron temperature $T_e=0.1$--30~eV), the total DR, the DE and the vibrational excitation change by at most 0.08\%, 0.07\% and 0.12\%; the DR into the Q2 states alone changes by up to 2.3\% at 0.1~eV, where it is negligible, and by at most 0.8\% at $T_e\ge1$~eV. The other ions and $N>0$ were not evaluated. The sign of equation~(\ref{eq:offshell}) cannot be absorbed either. It is the sign of level repulsion: the part of a dissociative continuum below $E$ lowers the phase $\pi\mu+\eta$ of the ionization channels and the part above $E$ raises it, so that at fixed nuclei the phase rises by $\pi$ through a resonance (section~\ref{sec:fixednuc}). The $2p\sigma_u$-core continua are coupled to first order by the configuration-interaction strengths $K_{bu}$ of Takagi, read from figure~2 of that work~\cite{Takagi2002} (re-plotted on the figure within 6\% of the maximum of each curve; the ends of the composite DE cover this reading error). $K_{bu}$ enters only the MQDT DE and the upper end of the composite DE; scaling it by 0.8 or 1.2 changes the DR rate coefficients of HD$^+$($v=0$) by less than 0.3\%. The MQDT DE, and with it the agreement with the DE of HD$^+$($v=0$) at 5--11~eV, therefore rests on the digitized $K_{bu}$.

\subsection{Electronic input}\label{sec:input}
\begin{figure}
\centering\includegraphics[width=\linewidth]{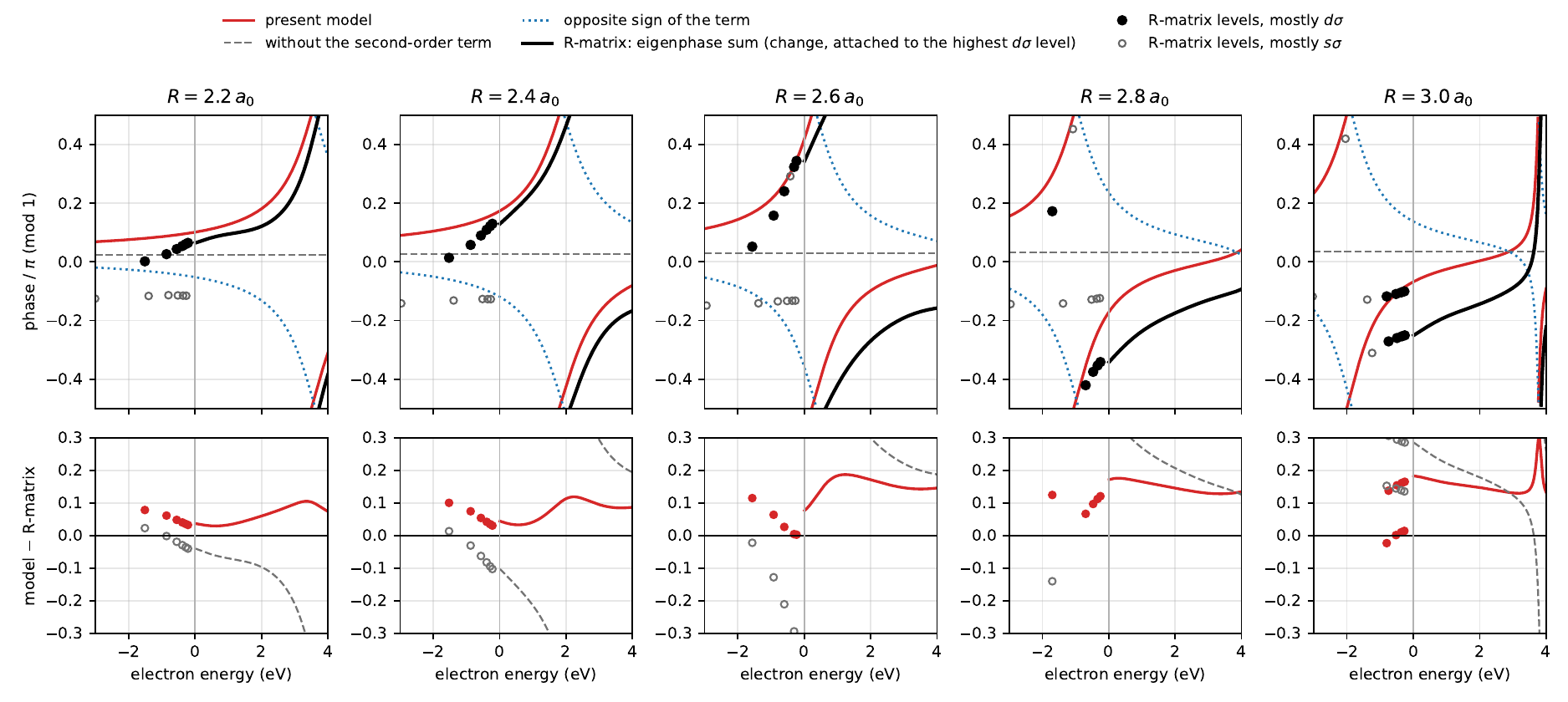}
\caption{Fixed-nuclei limit of the model for ${}^1\Sigma_g^+$ ($d\sigma$ channel). Each column shows the result with the nuclei held at one distance, $R=2.2$, 2.4, 2.6, 2.8 and $3.0~a_0$ from left to right. The horizontal axis is the electron energy measured from the $1s\sigma_g$ threshold. Upper row: phase in units of $\pi$ (mod 1). Curves: the present model, the diabatic quantum defect $\mu_d$ plus the wings of the dissociative states at the energy of the electron (full); the model without the second-order term, equation~(\ref{eq:offshell}) (dashed); the model with the opposite sign of the term (dotted). R-matrix calculation: quantum defects $-\nu$ (mod 1; $\nu$, effective quantum number) of the Rydberg levels below the threshold and, above it, the change of the eigenphase sum from its lowest energy, attached to the $d\sigma$ level of highest $\nu$ (thick line; this assumes that only the $d\sigma$ eigenchannel varies with energy). Because the ion is not spherical, the outer electron in a Rydberg level is a mixture of partial waves; filled circles mark the levels in which the $d\sigma$ wave ($l=2$, no angular momentum along the axis) has the largest weight, open circles those in which the $s\sigma$ wave ($l=0$) has. The $d\sigma$ levels are the ones to be compared with the curves. The figure tests the rise of the phase, i.e.\ the sign of the term, not its absolute value. Lower row: model minus R-matrix, at the $d\sigma$ levels with $\nu>2.5$ (circles) and along the eigenphase sum (lines). Here filled circles and full lines are for the present model, open circles and dashed lines for the model without the second-order term.}\label{fig:fixednuc}
\end{figure}

The electronic input is taken mainly from the tables of Tennyson~\cite{Tennyson1996}, which contain the results of R-matrix calculations of the collision of an electron with H$_2^+$ at 13 internuclear distances from 1 to $4~a_0$. For the electron and the ion together they cover the twelve symmetries ${}^{1,3}\Sigma_g^+$, ${}^{1,3}\Sigma_u^+$, ${}^{1,3}\Pi_u$, ${}^{1,3}\Pi_g$, ${}^{1,3}\Delta_g$ and ${}^{1,3}\Delta_u$, all of which we include. Tables~I and~II of that work give the energies of the doubly excited states Q1 and Q2 and their energy widths due to autoionization, the decay in which the state emits an electron and leaves an ion. Table~III gives the quantum defects of the Rydberg states built on the $1s\sigma_g$ core, obtained from scattering calculations just above the threshold. These quantum defects are adiabatic: at threshold they contain the wings of the doubly excited states, which the dissociative channels of the model produce again through equation~(\ref{eq:offshell}). The quantum defect $\mu(R)$ of the ionization channels in equation~(\ref{eq:F}) is therefore the diabatic one,
\begin{equation}\label{eq:mud}
\mu_d(R)=\mu^{\mathrm{III}}(R)-\sum_dw_d(R),\qquad w_d(R)=\frac{1}{\pi}\,\mathrm{arg}\!\left[\mathcal{E}_d(R)-E_{\mathrm{ion}}(R)+\mathrm{i}\,\frac{\Gamma_d(R)}{2}\right],
\end{equation}
where $\mu^{\mathrm{III}}$ is the quantum defect of table~III and $w_d$ is the wing of the doubly excited state $d$, that is, the phase at threshold of this state taken as an isolated resonance, in units of $\pi$. The sum of the $w_d$ runs over all doubly excited states that the model includes in that symmetry as dissociative channels. $\mathcal{E}_d(R)$ and $E_{\mathrm{ion}}(R)$ are the potential energies of the state $d$ and of the ion in its electronic ground state $1s\sigma_g$ at the internuclear distance $R$, so that $\mathcal{E}_d-E_{\mathrm{ion}}$ is the energy of the state measured from the ion curve. $\Gamma_d(R)$ is the part of the energy width of the state that belongs to the autoionization into the ion in the state $1s\sigma_g$; the rate of this decay is proportional to $\Gamma_d$. The value $\mu_d$ is called diabatic because the effect of the doubly excited states has been removed from it. The wing $w_d$ is close to 0 where the state lies above the ion curve by much more than its width, 1/2 where it crosses the curve, and close to 1 where it lies far below the curve. The wings are subtracted so that each doubly excited state enters the model once, through its dissociative channel, and is not counted twice; where $\mu_d$ is set to a chosen or constant value instead (below), this holds only approximately. The sum of the single phases is exact for one state and an approximation otherwise, since the reactance matrix, not the phase, is additive in the states. $\mu_d$ is built from quadratic fits to table~III for $R\le3~a_0$, goes linearly through the values at 3.5 and $4~a_0$ and is constant beyond (except for the $\Delta$ symmetries, below); for ${}^1\Pi_g$, ${}^3\Pi_g$ and ${}^3\Sigma_u^+$, whose first Q1 state crosses the threshold between 3.5 and $4~a_0$, where the subtraction is ill-conditioned, it has fixed values there (0.20 and 0.22, 0.15 and 0.22, and 0.52 at both distances). For ${}^1\Sigma_g^+$, where the wing of the $(2p\sigma_u)^2$ state passes through $1/2$ near $2.65~a_0$ and the two columns of the table exchange their character, $\mu_d$ is a straight line fitted for $R\le2.4~a_0$, $\mu_d=0.0219+0.0128\,(R/a_0-2)$, kept constant outside 1--$3~a_0$; its value at $2~a_0$ agrees with the 0.0218 of Takagi~\cite{Takagi1993}. For the four $\Delta$ symmetries $\mu_d$ is not taken from the table but from our fixed-nuclei R-matrix calculation, as the quantum defect of the $d\delta$ or $f\delta$ eigenchannel of the reaction matrix on the $1s\sigma_g$ core, followed to $5.0~a_0$ ($d\delta$) and $3.2~a_0$ ($f\delta$) and constant beyond; the $\Sigma$ and $\Pi$ symmetries use table~III. The $\Delta$ columns of that table alternate between two branches of opposite sign from one $R$ to the next.
The energies and widths of the doubly excited states are the printed values of tables~I and~II of Tennyson, with the exceptions given below. The $(2p\sigma_u)^2\,{}^1\Sigma_g^+$ state crosses the ion curve near $2.65~a_0$ and dominates the DR of the lowest levels. For $R\le2.4~a_0$ its width and energy are Tennyson's; beyond, up to $3.2~a_0$, they are the width and the energy of our Feshbach projection~\cite{Feshbach1962}, the energy shifted by our R-matrix level shift. Near $3.3~a_0$ the diabatic state crosses the $(1s\sigma_g)(2s\sigma_g)$ Rydberg curve, beyond which the adiabatic curve already contains the Rydberg admixture; the coupling is brought to zero at the switching radius $R_{sw}=3.4~a_0$, inside the estimated range 3.3--3.5~$a_0$. It was preferred to $3.6~a_0$, Takagi's value~\cite{Takagi2002}, after both had been compared with the storage-ring data of HD$^+$($v=0$), so that the comparison with these data is not an independent test of it. That comparison was made with a frame transformation for HD$^+$ and with the quantum defects of table~III without equation~(\ref{eq:mud}); with the present model the DR of HD$^+$($v=0$, $N^+=0$) in the intervals between 0.4 and 4~eV is 0.47--0.87 times the mean of the three rings with $3.4~a_0$ and 0.36--0.72 times with $3.6~a_0$, so that $3.4~a_0$ remains the closer of the two. Over the estimated range 3.3--3.5~$a_0$ the DR of the levels $v=0$--3 of H$_2^+$ at $T_e=0.1$~eV is 0.73--1.12 times and the Franck--Condon average at 0.1--1~eV 0.99--1.00 times that of the data tables; with $3.6~a_0$, outside this range, the factors are 0.45--0.99 and 0.94--0.99. The Q2 states use our R-matrix widths for the six main states. Our fixed-nuclei R-matrix calculations (code UKRMol+~\cite{Masin2020,Tennyson2010}, basis set aug-cc-pVTZ~\cite{Dunning1989,Kendall1992}) reproduce Tennyson's energies within 0.32~eV for the Q1 states at $R=1.4$--$2.0~a_0$ (0.16~eV for the lowest series) and within 0.31~eV for the Q2 states at $2.0~a_0$ (0.47~eV over $R=1.4$--$4~a_0$).
\paragraph{Fixed-nuclei limit.}\label{sec:fixednuc} If the nuclei are held at a fixed distance $R$, the phase of the scattered electron must rise by $\pi$ as its energy passes through a resonance. This requirement determines the sign of the second-order term, equation~(\ref{eq:offshell}): with the opposite sign the phase would fall. The sign was thus not chosen by comparing calculated cross sections with experiment. This limit does not confirm the absolute quantum defects (below). The choices that were made after comparisons with experiment are listed in table~\ref{tab:status}. In this limit the quantum defect of the model at threshold is $\mu_d+\sum_dw_d$ (within the approximation stated above), and above the threshold its phase can be compared with the eigenphase sum of our R-matrix calculation at the same $R$ (figure~\ref{fig:fixednuc}). For ${}^1\Sigma_g^+$ the sum of the $s$ and $d$ defects at threshold reproduces table~III within 0.02 for $R\le2.6~a_0$ and within 0.08 at 2.8--$4~a_0$; between 0.01 and 2~eV the phase of the model rises by 0.07--0.48 at $R=2.2$--$3.0~a_0$, the R-matrix eigenphase sum by 0.06--0.39 (in units of $\pi$; with the opposite sign of equation~(\ref{eq:offshell}) the phase would fall by the same amounts, and without the term it would not change). This rise supports the sign only. In absolute value the phase of the model lies above the R-matrix result (lower row of figure~\ref{fig:fixednuc}): by 0.03--0.06, 0.03--0.11, 0.08--0.19, 0.15--0.18 and 0.15--0.18 at $R=2.2$, 2.4, 2.6, 2.8 and $3.0~a_0$ between 0.01 and 2~eV, where the R-matrix eigenphase sum is attached to its highest $d\sigma$ level, and by $-0.02$ to 0.17 at the $d\sigma$ levels below the threshold. The difference grows from 2.2 to $2.8~a_0$; since the model reproduces table~III at threshold for $R\le2.6~a_0$, it is there a difference between table~III and our R-matrix calculation. Possible origins are the division of the phase between the $s$ and $d$ waves and the energy of the resonance; we have not separated them, and therefore keep table~III here, whereas for the $\Delta$ symmetries, with one wave per eigenchannel, the R-matrix value is used. With $\mu_d$ of ${}^1\Sigma_g^+$ fitted to the R-matrix phase instead, the Franck--Condon-averaged DR of H$_2^+$ is 0.98--0.99 times that of the data tables at $T_e=0.1$--1~eV and the DR of single levels $v=0$--3 0.60--1.22 times at 0.1~eV (rotationally adiabatic, $N=0$). Exactly solvable models of a level coupled to a continuum, of the double counting of a wing and of the first-order block with three channels are part of the tests of the code.

\paragraph{Uncertain elements at large $R$.}\label{sec:weak} Three elements of the model are uncertain at large $R$: (a) Tennyson's Q1 widths end at 3--$3.5~a_0$ and are extrapolated; (b) the values of $\mu_d$ at 3.5 and $4~a_0$ of the three symmetries named above are chosen, and $\mu_d$ is held constant beyond $4~a_0$ (${}^1\Sigma_g^+$: outside 1--$3~a_0$); (c) the box wall reflects the probability flux of the closed nuclear continuum (the probability per unit time that the two nuclei, moving apart, pass a given distance), which would otherwise leave towards separated atoms. In addition, the single-partial-wave model produces Rydberg members of principal quantum number $n\le l$ ($l$, the partial wave) that do not exist; the outgoing-wave model leaves them out, the reflecting-box model keeps them (section~\ref{sec:twomodels}). (a) and (b) enter as model variants (class 3 of section~\ref{sec:uncert}); the range of the choice (b) was evaluated with rotationally adiabatic variants; for (c) we give two models (section~\ref{sec:twomodels}). The box radius is itself a chosen value, on which the DR of the lowest levels at low temperature depends in the reflecting-box model (section~\ref{sec:guide}).

\subsection{Nuclear motion and rotation}\label{sec:rot}
The electronic input is common to the six ions, which differ in the nuclear mass; the heteronuclear ions differ, in addition, in the gerade/ungerade mixing and in the treatment of rotation described below. For each $N\le35$ the centrifugal term is added to all curves; the splitting of the rotational levels by the electron and nuclear spins is neglected. Above 1.1~eV collision energy the calculation is rotationally adiabatic: the ion is assumed to keep its rotational level during the collision ($N^+=N$), and the rotation enters only through the centrifugal term. This calculation therefore contains neither rotational transitions nor the capture of the electron with a simultaneous rotational excitation of the ion. Below 1.1~eV we use, for the homonuclear ions, the rotational frame transformation~\cite{ChangFano1972,Takagi1993}: for each total angular momentum $N$ (without spin) the matrices of equation~(\ref{eq:F}), computed for each projection $\Lambda$ of the partial wave $l$ with the centrifugal term of $N$, are transformed to the vibrational wave functions $(v',N^+)$ of the ion,
\begin{equation}\label{eq:ft}
\begin{gathered}
\mathcal{F}^{c,N}_{v'N^+,\alpha\Lambda}=\left[\frac{2N^++1}{2N+1}\right]^{1/2}\langle l\Lambda\,N^+0|N\Lambda\rangle\sum_v W^{N^+N}_{v'v}\,\mathcal{F}^{c,\Lambda}_{v\alpha},\\
\mathbf{W}^{N^+N}=\mathbf{O}\,(\mathbf{O}^{\rm T}\mathbf{O})^{-1/2},\qquad O_{v'v}=\langle\chi^{N^+}_{v'}|\chi^{N}_{v}\rangle
\end{gathered}
\end{equation}
(likewise $\mathcal{F}^{s}$), with the Clebsch--Gordan coefficient $\langle l\Lambda\,N^+0|N\Lambda\rangle$. For $\Lambda>0$ the channels are the two parity combinations of $\pm\Lambda$: each couples only to the $N^+$ with $l+N^++N$ even, or only to those with $l+N^++N$ odd, and the coefficient is $\sqrt2$ times that of equation~(\ref{eq:ft}). The functions $\chi^{N}_{v}$ that are transformed are the vibrational levels bound with the centrifugal term of $N$ and the $n_{\rm box}$ lowest box functions of the nuclear continuum above them ($n_{\rm box}=100$, 140 and 175 for H$_2^+$, D$_2^+$ and T$_2^+$, chosen to reach about the same energy above the dissociation limit); the functions $\chi^{N^+}_{v'}$ are the same number of the lowest eigenfunctions of the box Hamiltonian with the centrifugal term of $N^+$, its bound levels and the box functions above them. The overlap matrix $\mathbf{O}$ of two such truncated sets is not orthogonal, and $\mathbf{W}^{N^+N}$ is the orthogonal factor of its polar decomposition: the orthogonal matrix closest to $\mathbf{O}$, equal to it for complete sets. The closed channels are eliminated with the energies of the functions $(v',N^+)$, and
\begin{equation}\label{eq:ftxs}
\sigma_{vN^+\to f}=\frac{\pi}{k^2}\sum_{N}\sum_{\mathrm{sym}}\frac{2S+1}{4}\,\frac{2N+1}{2N^++1}\,\bigl|\mathbf{S}^{N}_{f,vN^+}\bigr|^2,\qquad k^2=2(E-E_{vN^+}),
\end{equation}
where $E_{vN^+}$ is the energy of the initial level and the sum over the symmetries includes, for $\Lambda>0$, both parity combinations. The weight is the spin weight $(2S+1)/4$ alone: the factor of 2 that $\rho$ contains for $\Lambda>0$ in the rotationally adiabatic cross section arises here from the two parity combinations. The dissociative channels and the DE through the $2p\sigma_u$ continuum are kept rotationally adiabatic. A final function $(v',N^{+\prime})$ above the dissociation limit, an open box function of the nuclear continuum of $1s\sigma_g$, is counted as DE; for a level bound by less than the rotational spacing a rotational excitation thus becomes dissociation. For the homonuclear ions the two calculations are joined at 1.1~eV without smoothing, and their different treatment of the closed-channel resonances leaves a structure there in the cross sections of single levels.

For the heteronuclear ions the permanent dipole mixes the $p\lambda$ and $d\lambda$ waves. The data tables of HD$^+$, HT$^+$ and DT$^+$ are rotationally adiabatic at all collision energies, because the frame transformation with this mixing is not verified: the mixing enters only between the bound vibrational levels, not in the rows of the box continuum, which the transformation combines with them. The tests of the algebra are passed, but a test with scaled rotational energies for HD$^+$($v=0$) is inconclusive. With the rotational energies multiplied by 0.1, 0.25, 0.5 and 1 the ratio of the frame-transformed to the rotationally adiabatic rate coefficient at $T_e=0.1$~eV is 0.98, 1.03, 1.85 and 1.37: it returns to about 1 at small scale, as it should, but is not monotonic, and few resonances carry the excess (0.63--0.90 of its positive part lies in the five largest of the 10~meV intervals of the collision energy). This does not show whether the result at full scale is right, since the resonances that carry the DR of a single level move with the rotational energies and can cause such a variation in a correct transformation also. Without the mixing the model would change at 1.1~eV, above which the rotationally adiabatic calculation contains the mixing.

How much the frame transformation changes the DR at low temperature is seen for $N^+=0$ of H$_2^+$, D$_2^+$ and T$_2^+$. For the single levels $v\le8$ the frame-transformed rate coefficient of the data tables is 0.35--4.26 times the rotationally adiabatic one at $T_e=0.1$~eV (0.84--2.84 for H$_2^+$, 1.00--3.06 for D$_2^+$ and 0.35--4.26 for T$_2^+$), 0.42--2.39 times at 0.3~eV and 0.63--1.51 times at 1~eV; for the Franck--Condon averages the factors are 1.14--1.22, 1.07--1.09 and 1.02. Part of the difference is the energy grid (cell averages from 0.5~meV against points from 10~meV). With both calculations on the points of one 0.25~meV grid from 10~meV, and with HD$^+$ (without the mixing) as a fourth ion, the ratio at 0.1~eV is 0.66--2.40 (geometric mean 1.26) for the single levels and 1.11--1.21 for the averages; for $v=0$ of D$_2^+$ and T$_2^+$ this grid does not yet fix the ratio: with every second point it is 1.00--1.91. From these results we assume that the two calculations differ to a similar degree for the heteronuclear ions. The DR of their single levels is then uncertain by a factor from about one third to four at 0.1~eV, and their Franck--Condon averages are probably too low at low temperature, by factors like those just given; no correction is applied to the data tables. As a precaution the reference value of the heteronuclear ions is given only for $T_e\ge1$~eV.

The rotational transitions of the heteronuclear ions are the Coulomb--Born parts only. For even $\Delta N^+$ this is only a minor part of the whole (2--21\% of the interpolated total for $N^+=0\to2$ and $1\to3$ of HD$^+$, $v\le8$, $T_e=0.1$--3~eV), so that these entries are not to be used. The MQDT part that they lack can be taken from the homonuclear ions in the cases that were tested: without the mixing, the MQDT part of the excitations $N^+=0\to2$ and $1\to3$ of HD$^+$ ($v\le8$, $T_e=0.1$--3~eV) is 0.97--1.03 and 0.98--1.03 times its interpolation in the logarithm of the reduced mass between H$_2^+$ and D$_2^+$; the effect of the mixing on it was not evaluated with the present model, and for HT$^+$, DT$^+$, higher $N^+$ and higher $v$ the interpolation is an assumption. For odd $\Delta N^+$ a frame transformation restricted to the bound levels, with the mixing, gives an MQDT part of 3--5\% ($N^+=0\to1$) and 4--8\% ($1\to2$; total angular momenta $N\le3$ only) of the dipole Coulomb--Born part at $T_e=0.1$~eV (computed with the quantum defects of the $\Delta$ symmetries fitted to table~III).

\subsection{Products and energy grids}\label{sec:numerics}
The principal quantum number $n$ of the excited atom formed by DR follows from the dissociative state through which the DR proceeds. When the nuclei move apart, the energy of each dissociative state approaches that of two separate atoms with definite $n$; the DR through this state is counted as producing these atoms~\cite{Takagi2002}. There are two exceptions. First, for five of the Q1 states, the lowest one of ${}^1\Sigma_u^+$, ${}^1\Pi_g$, ${}^3\Pi_g$ and ${}^3\Sigma_u^+$ ($n=2$) and the third one of ${}^3\Sigma_u^+$ ($n=3$), the excited atom is assigned to $n+1$ instead of $n$ where the energy allows it, for ${}^3\Pi_g$ with a probability of 0.6 and for the others always. This represents mainly transitions between the states at large $R$, which the model omits; the probabilities were adjusted to the fragment distribution measured at 7.74~eV~\cite{Zajfman1995}. Second, the DR through the $(2p\sigma_u)^2$ state is transferred to $n\ge3$ at the crossings of this state with the Rydberg states, with the probabilities of the Landau--Zener formula; the remainder gives $n=2$. The resulting distribution over $n$ is indicative.
The data tables hold the 19, 22, 23, 27, 30 and 33 vibrational levels ($N^+=0$; H$_2^+$ to T$_2^+$) bound in the $20~a_0$ box; the highest one or two of each ion (bound by at most 0.31~meV in an $80~a_0$ box) are missing. For $N^+=0$ of the homonuclear ions the frame transformation averages the DR cross section over energy cells of 15.6 or 31.25~$\mu$eV from 0.5~meV up to a total energy of 0.6~eV above the lowest level, so that resonances narrower than the grid enter with their full area; above 0.6~eV it is evaluated at the points of a 0.25~meV grid. Above 1.1~eV collision energy the rotationally adiabatic calculation uses a grid of 4~meV or coarser. The levels $N^+=0$ with thresholds above 0.6~eV ($v\ge3$ of H$_2^+$; $v\ge4$ of D$_2^+$ and T$_2^+$; 57, 62 and 73\% of the Franck--Condon population of H$_2^+$, D$_2^+$ and T$_2^+$) are therefore not cell-averaged at any collision energy, and their rate coefficients at $T_e\le1$~eV contain the sampling error of the point grid. This error is estimated from its two halves. For the homonuclear ions the DE and the transitions between levels are point values on the 0.25~meV grid for all $N^+$, and for $N^+\ge1$ the cross sections are point values on a 0.25~meV grid from 10~meV. The cell-averaged grid of $N^+\ge1$ reaches 2.40~eV above the lowest level and is applied to the levels whose threshold lies at least 0.15~eV below its end; these levels are in the data tables: 218 of the 402 levels $N^+\ge1$ of H$_2^+$, all with $N^+\le23$, and 420 of the 723 of D$_2^+$, all with $N^+\le32$ (T$_2^+$: 583 of 956, up to $N^+=35$). The other levels $N^+\ge1$ are not converged on the energy grid at $T_e\le1$~eV. The rotationally adiabatic cross sections of the heteronuclear ions are point values on a 0.25~meV grid up to a total energy of 3.3~eV above the lowest level and on the grid of 4~meV or coarser above it; all levels of these ions are not converged on the energy grid at $T_e\le1$~eV. In addition, \truncnote; the exception is the DR of the 34 levels $N^+=33$--35 of T$_2^+$ on the cell-averaged grid, whose runs extend to $N=38$. If the missing $N$ carry the same shares of the DR as the three highest $N$ of the levels $N^+=30$--32 of the same ion, the DR of $N^+=33$ is too low by at most 2.3\%, that of $N^+=34$ by 12--62\%, and that of $N^+=35$ can be used as a lower bound only. \ftnote.

\subsection{Two models of the closed nuclear continuum}\label{sec:twomodels}
The reflecting-box model is the model described so far, as in earlier two-step MQDT~\cite{Giusti1980,Takagi2002}. For the element (c) of section~\ref{sec:weak} the outgoing-wave model imposes an outgoing wave, as is done in other forms for the competition of ionization and dissociation in neutral molecules~\cite{JungenRoss1997,HamiltonGreene2002} and for the DR of H$_3^+$~\cite{KokooulineGreene2003}: the box Hamiltonian $H$ of the closed part of the nuclear continuum is diagonalized with a complex absorbing potential~\cite{RissMeyer1993},
\begin{equation}\label{eq:cap}
H\to H-\mathrm{i}\,\eta_{\rm abs}\left[\frac{R-R_{\max}+L}{L}\right]^2\quad(R>R_{\max}-L),\qquad \tan\pi\nu_k\to \mathbf{Y}\tan\pi\nu(\varepsilon')\,\mathbf{Y}^{-1},
\end{equation}
with the box radius $R_{\max}=20~a_0$, the width $L=6~a_0$ and the strength $\eta_{\rm abs}=0.02~E_h$ ($E_h$, hartree) of the absorbing layer, where $\nu_k$ are the effective quantum numbers of the channels $k$ of the closed nuclear continuum, $\varepsilon'$ and $\mathbf{Y}$ are the complex eigenvalues and eigenvectors of this Hamiltonian and the replacement is made in the block of these channels in equation~(\ref{eq:elim}); the Rydberg members $n\le l$ are removed in the rows of the closed nuclear continuum. As to the settings of the absorbing layer, with box radii of 26 and $32~a_0$, with $\eta_{\rm abs}=0.005$ and $0.08~E_h$ and with $L=9~a_0$ the Franck--Condon-averaged DR of the outgoing-wave model of H$_2^+$ and T$_2^+$ changes by at most 0.2\% (rotationally adiabatic, $N=0$, $T_e=0.01$--1~eV). In the closed Rydberg channels the electron is bound to the ion in an orbital $n$, so that nuclei moving apart leave an atom H($n$). The absorbing layer takes up the probability flux that reaches it, and the flux absorbed through the channels $n\ge2$ is therefore counted as DR: with $k^{\rm surv}$ the DR that survives in the dissociative channels and $k^{\rm abs}_{n\ge2}$ the absorbed flux, the model is $k^{\rm out}=k^{\rm surv}+k^{\rm abs}_{n\ge2}$, and the factors quoted for it are $k^{\rm out}/k^{\rm box}$ relative to the reflecting box $k^{\rm box}$.

This is not the limit without reflection itself. (i) The quantum defects of the closed channels are constant beyond a few $a_0$, so that their curves do not tend to the limits H(1s)$+$H($n$): the members near $n=3$ are bound too deeply, and flux is absorbed at total energies below the opening of H($n=3$). (ii) The absorber acts only among the box states that are closed at the total energy; the open ones remain reflected. (iii) The flux through the members assigned to $n=1$, for which a constant quantum defect is not valid, is not counted. (iv) The added flux leaves towards the same atoms as the products of the Q1 channels, and whether part of it is counted twice was not examined. Because of (i) and (iv) the model may overestimate the DR; we use it as a sensitivity test of the closed nuclear continuum, not as a second set of level-resolved data.

The outgoing-wave model is available only in the rotationally adiabatic calculation, which we performed for every level of all six ions with the centrifugal term of seven values of $N$ ($N=0$, 2, 5, 10, 15, 20 and 30, the nodes). The inputs are those of the data tables with one exception: for the quantum defects of the $\Delta$ symmetries all runs but those of $N=0$ of the homonuclear ions use values fitted to Tennyson's table~III instead of the values of our R-matrix calculation (section~\ref{sec:input}). With the latter in all runs the outgoing-wave values would differ by at most 0.5\% for the Franck--Condon average, 2.4\% for the levels $v=0$--5 and 5.8\% for any single level. The result of the outgoing-wave model is given as the value of the reflecting-box model times the factor of the level, interpolated linearly in $N^+$ between the nodes; for the homonuclear ions at $T_e\le1$~eV the factor of the rotationally adiabatic calculation is applied to a frame-transformed value. Only averages over the levels can be used: the factor of a single level is an indication of the size of the effect, not a correction of that level. The runs have an energy grid of 4~meV (0.25~meV for $N=0$ of the homonuclear ions), and on the coarser grid the value of a single level depends on the position of the grid points; where the DR of a level is very small the factor changes erratically with $N$, and such entries of $v=0$ of D$_2^+$, DT$^+$ and T$_2^+$ between the nodes are not given. For the Franck--Condon-averaged DR ($N^+=0$, six ions) the factor $k^{\rm out}/k^{\rm box}$ is 1.08--1.32 at $T_e=0.1$--10~eV. At $T_e\le1$~eV it is, for the homonuclear ions, not the result of a frame transformation with outgoing waves. We tested this transfer for the lowest levels of H$_2^+$, D$_2^+$ and T$_2^+$ with a frame transformation with outgoing waves ($N=0$--3, $T_e=0.1$ and 0.3~eV). For single levels the factor of the frame transformation is 0.83--1.53 times the rotationally adiabatic one: for $v=3$ of H$_2^+$ at 0.1~eV it is 1.27, in the frame transformation 1.06. For the Franck--Condon-weighted sum the ratio of the two factors is 1.00 and 1.00 (H$_2^+$) and 0.97 and 0.98 (D$_2^+$) at 0.1 and 0.3~eV. The transferred values can therefore be used for averages only, at the nodes as between them.

The storage-ring data for HD$^+$($v=0$) do not decide between the two models (section~\ref{sec:hd}), and no comparison tests them for excited levels; we give both. Unless stated otherwise, the data tables, the numbered tables and the figures are those of the reflecting-box model: it is built as in the earlier two-step calculations with which we compare, and only this model was computed for every $N^+$ and, for the homonuclear ions, with the frame transformation. For the same reason it keeps the members $n\le l$ that do not exist. Without them the Franck--Condon average would be 0.99--1.01 times that of the reflecting-box model (H$_2^+$ and T$_2^+$, rotationally adiabatic, $N=0$, $T_e=0.1$--1~eV). The factor between the two models depends on the inputs (a) and (b).

\section{Results}\label{sec:results}

\subsection{HD$^+$($v=0$) and the storage-ring experiments}\label{sec:hd}
\begin{figure}
\centering\includegraphics[width=0.92\textwidth]{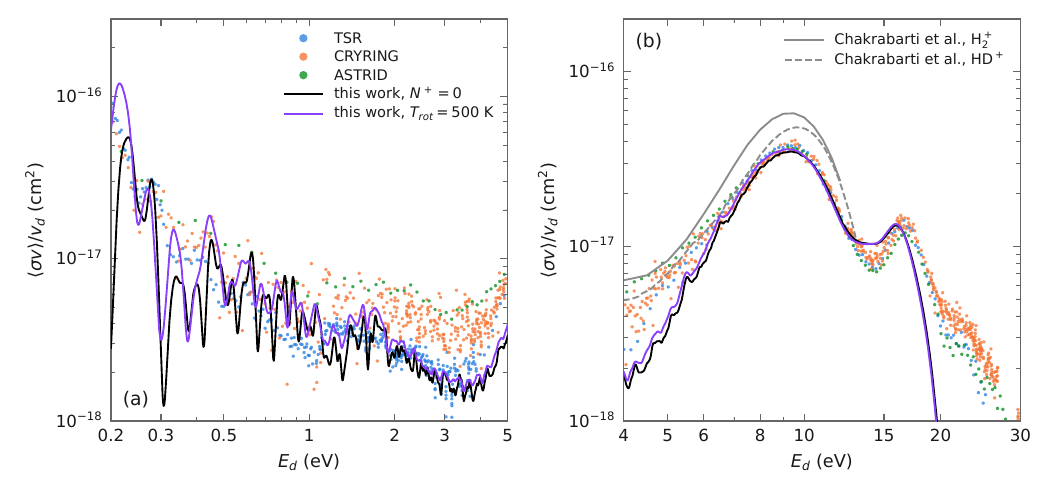}
\caption{DR of HD$^+$($v=0$), $\langle\sigma v\rangle/v_d$ against the detuning energy $E_d$ ($v_d=(2E_d/m_e)^{1/2}$, $m_e$ the electron mass). Points: TSR, CRYRING and ASTRID as compiled by Al-Khalili et al.~\cite{AlKhalili2003}, read from their figures~6 and~8. This work, reflecting-box model with the switching radius $R_{sw}=3.4~a_0$, convolved with the CRYRING velocity distribution, fragments with principal quantum number $n<9$: black line, rotational level $N^+=0$; purple line, average over the rotational temperature $T_{rot}=500$~K (both rotationally adiabatic). Grey lines in (b): second-order results of~\cite{Chakrabarti2013} for H$_2^+$ (full) and HD$^+$ (dashed), not convolved.}
\label{fig:dr}
\end{figure}

We first compare the DR of HD$^+$($v=0$) with experiment. HD$^+$ has a permanent dipole moment and relaxes to $v=0$ by infrared emission while it is stored in a ring, so that the DR of a single vibrational level can be measured; it has been measured in the three storage rings TSR, CRYRING and ASTRID~\cite{AlKhalili2003}. Table~\ref{tab:hd2} compares both models with the three rings, after convolution with the CRYRING velocity distribution and averaging over a rotational temperature $T_{rot}=500$~K; figure~\ref{fig:dr} shows the data and the reflecting-box model.

Two points limit what this comparison can test. First, the switching radius, the distance beyond which the coupling of the $(2p\sigma_u)^2$ state is set to zero (section~\ref{sec:input}), was chosen after a comparison with these data; for the reflecting-box model the comparison is therefore a calibration, not a test. Second, the cross sections of HD$^+$ are rotationally adiabatic at all collision energies (section~\ref{sec:rot}); the comparison therefore does not test the frame transformation, and below 1.1~eV it carries the uncertainty of a single level given in that section.

At the main peak (9.8~eV) and at 12--13~eV both models lie within 13\% of the three rings. At 14--16~eV both are 1.05--1.43 times the experiments, for which we have found no cause. At 17.5~eV and at 20~eV they give 0.60--0.71 and 0.11--0.15 times the experiments, because resonances converging to higher ion cores are absent. At 4--5 and 5--6~eV the reflecting-box model lies below all three rings (0.64, 0.52 and 0.38 times TSR, CRYRING and ASTRID at 4--5~eV; 0.77, 0.75 and 0.63 at 5--6~eV) and the outgoing-wave model between them or above (1.40, 1.12 and 0.83; 1.29, 1.25 and 1.05); neither model can be said to agree with the experiments in these intervals. At 7~eV the ratios of the two models to the experiments are 0.85--0.99 and 1.13--1.31. Between 0.4 and 4~eV the three rings differ by a factor of 1.9--2.4; there the reflecting-box model is 0.51--1.02 times their mean and the outgoing-wave model 0.92--1.28 times (intervals from 0.63~eV). For $v=0$ the two models differ by more than their Franck--Condon averages do: in the intervals between 1.25 and 6~eV the outgoing-wave model is 1.67--2.23 times the reflecting-box model, against the factors of the Franck--Condon averages given in section~\ref{sec:twomodels}. This comparison does not decide between them: the switching radius was chosen with the reflecting-box model, in an earlier form (section~\ref{sec:input}), and was not chosen again for the outgoing-wave model, the $\Delta$ and ${}^3\Sigma_g^+$ symmetries and the second-order term of the Q2 states were added to the reflecting-box model after its disagreement at 7 and 13--17.5~eV, and the factor of the outgoing-wave model is that of the calculation with $N=0$ (caption of table~\ref{tab:hd2}). The thermal rate coefficients of the reflecting-box model at 0.1--0.3~eV are 0.61--0.87 times the individual ring data for $T_{rot}=500$~K, below all three rings; the uncertainty of single levels at low temperature (section~\ref{sec:rot}) applies to this comparison.
\begin{table}[!htb]
\caption{DR of HD$^+$($v=0$), $\langle\sigma v\rangle/v_d$ ($\langle\sigma v\rangle$, rate coefficient at the detuning energy $E_d$; $v_d$, electron velocity at $E_d$, figure~\ref{fig:dr}) averaged over energy intervals: ratios of the two models to the three storage rings as compiled by Al-Khalili et al.~\cite{AlKhalili2003} and to the mean of the three (interval averages and, from 7~eV, values at the stated energy; both models convolved with the CRYRING velocity distribution, rotational temperature $T_{rot}=500$~K). The experimental values are averages over the points read from the published figures. The outgoing-wave model is the reflecting-box model times the ratio of the two models in the rotationally adiabatic calculation with total angular momentum $N=0$, both convolved with the CRYRING velocity distribution and compared for the fragments with principal quantum number $n<9$ (last column, Factor); above 13.5~eV this factor differs from 1 by less than 1\%.}
\label{tab:hd2}
\centering\scriptsize\setlength{\tabcolsep}{4pt}
\begin{tabular}{lccccccccc}
\toprule
 & \multicolumn{4}{c}{Reflecting-box model} & \multicolumn{4}{c}{Outgoing-wave model} & \\
Interval (eV) & TSR & CRYRING & ASTRID & mean & TSR & CRYRING & ASTRID & mean & Factor\\
\midrule
0.4--0.63 & 1.47 & 1.05 & 0.77 & 1.02 & 1.58 & 1.13 & 0.83 & 1.10 & 1.08\\
0.63--0.8 & 1.37 & 0.93 & 0.65 & 0.90 & 1.41 & 0.96 & 0.66 & 0.92 & 1.03\\
0.8--1.25 & 1.42 & 0.89 & 0.66 & 0.90 & 1.79 & 1.13 & 0.84 & 1.14 & 1.27\\
1.25--1.6 & 1.15 & 0.75 & 0.56 & 0.75 & 1.96 & 1.28 & 0.95 & 1.28 & 1.71\\
1.6--2.5 & 1.20 & 0.71 & 0.51 & 0.71 & 2.07 & 1.22 & 0.88 & 1.23 & 1.73\\
2.5--4 & 0.91 & 0.47 & 0.38 & 0.51 & 2.03 & 1.05 & 0.84 & 1.14 & 2.23\\
4--5 & 0.64 & 0.52 & 0.38 & 0.49 & 1.40 & 1.12 & 0.83 & 1.07 & 2.17\\
5--6 & 0.77 & 0.75 & 0.63 & 0.71 & 1.29 & 1.25 & 1.05 & 1.19 & 1.67\\
7 & 0.92 & 0.99 & 0.85 & 0.91 & 1.23 & 1.31 & 1.13 & 1.22 & 1.33\\
9.8 & 0.93 & 0.98 & 0.97 & 0.96 & 0.98 & 1.03 & 1.02 & 1.01 & 1.05\\
12 & 0.93 & 0.89 & 0.94 & 0.92 & 0.94 & 0.91 & 0.95 & 0.93 & 1.01\\
13 & 1.08 & 0.98 & 1.11 & 1.05 & 1.09 & 0.98 & 1.12 & 1.06 & 1.01\\
14 & 1.32 & 1.20 & 1.40 & 1.30 & 1.32 & 1.21 & 1.40 & 1.31 & 1.00\\
15 & 1.25 & 1.19 & 1.43 & 1.28 & 1.26 & 1.19 & 1.43 & 1.28 & 1.00\\
16 & 1.07 & 1.05 & 1.27 & 1.12 & 1.07 & 1.05 & 1.27 & 1.12 & 1.00\\
17.5 & 0.64 & 0.60 & 0.71 & 0.65 & 0.64 & 0.60 & 0.71 & 0.65 & 1.00\\
20 & 0.14 & 0.11 & 0.15 & 0.13 & 0.14 & 0.11 & 0.15 & 0.13 & 1.00\\
\bottomrule
\end{tabular}
\end{table}

\subsection{The six isotopologues: $v=0$ and the excited levels}\label{sec:iso}
This section compares the rate coefficients of the vibrational and rotational levels of the six ions. The electronic input is common to all six, so that the differences between the ions come mainly from the nuclear mass (section~\ref{sec:rot}). We first compare the DR of the lowest level, $v=0$, between the ions and with measurements on cold ions, then that of the excited levels at equal vibrational energy, and finally show the dependence on the vibrational and the rotational level.

The DR of $v=0$ depends strongly on the mass: at the grid points from $T_e=0.1$ to 1~eV the rate coefficient of T$_2^+$ is 9--17 times smaller than that of H$_2^+$. The DR of the lowest levels proceeds mainly through the $(2p\sigma_u)^2$ state, whose curve crosses the ion curve near $2.65~a_0$, outside the classically allowed region of $v=0$. The heavier the nuclei, the less the vibrational wave function $\chi_v(R)$ extends beyond this region. The probability density $|\chi_{v=0}|^2$ of finding the two nuclei at the distance of the crossing, $2.65~a_0$, falls by a factor of 10 from H$_2^+$ to T$_2^+$, of the same order as the difference of the rate coefficients. This probability density alone does not explain the ratio: for $v=1$ it falls by a factor of 4.6 and the rate coefficient by 11--14. The ratio of T$_2^+$ to H$_2^+$ for $v=0$ is strongly model dependent: it changes by factors of 0.23--5.4 at $T_e=0.1$--1~eV over the variants of the inputs computed for both ions (changes below twice the scatter of the energy grid not counted). The value of $v=0$ of H$_2^+$ at 0.1~eV alone changes by $-21$\% to $+36$\% with the settings of the frame-transformed calculation (section~\ref{sec:guide}); at $T_e\le1$~eV a ratio between a heteronuclear and a homonuclear ion contains, in addition, the difference between the rotationally adiabatic calculation and the frame transformation (section~\ref{sec:rot}), so that the order of HD$^+$ and HT$^+$ relative to H$_2^+$ at these temperatures is not established.

The absolute DR of the lowest levels can be compared with measurements on cold ions. The model lies below the two measurements compared here (a third, of Zhaunerchyk et al.~\cite{Zhaunerchyk2007}, taken near zero collision energy, which the model does not reproduce, is in section~\ref{sec:valsum}): for stored D$_2^+$ with an inferred population (68\% in $v=0$)~\cite{Larsson1994} the model is 0.26--0.36 times the measurement at $E_d=0.001$--0.1~eV, and for the nominally cold H$_2^+$ beam of Andersen et al.\ ($v=0$ and 1) 0.20--0.57 times in the median. Both ratios depend on residual excited ions in the beams and indicate the absolute DR of the lowest levels, not the mass dependence.

\begin{figure}
\centering\includegraphics[width=0.92\textwidth]{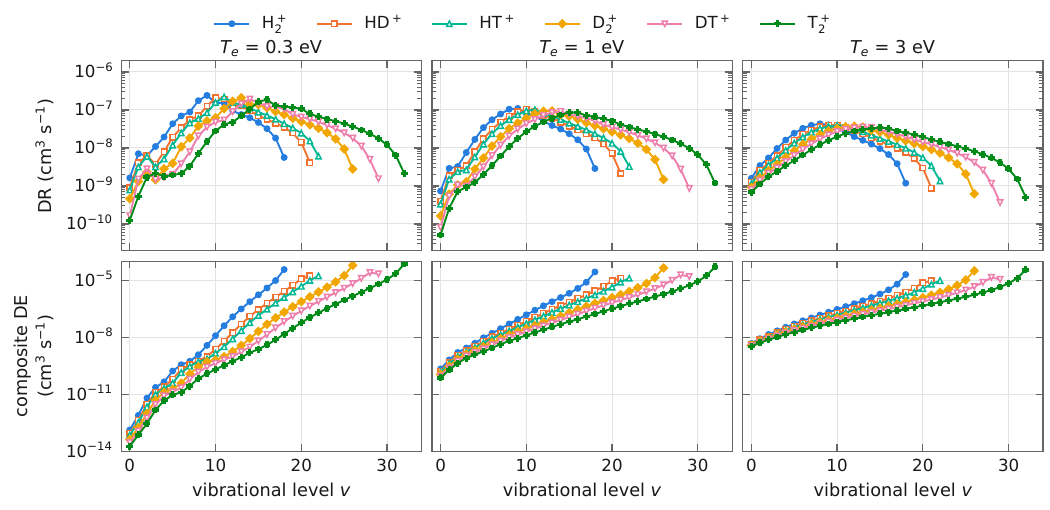}
\caption{Rate coefficients of the rotational level $N^+=0$ against the vibrational level $v$ at the electron temperatures $T_e=0.3$, 1 and 3~eV (interpolated in $\log T_e$): DR of the reflecting-box model (upper row) and composite DE (lower row) of the six ions. Below 1.1~eV collision energy the DR of the homonuclear ions (filled symbols) is frame-transformed and that of the heteronuclear ions (open symbols) rotationally adiabatic, so that at 0.3 and 1~eV the two groups do not form one isotope sequence.}
\label{fig:levels}
\end{figure}

\begin{figure}
\centering\includegraphics[width=0.75\textwidth]{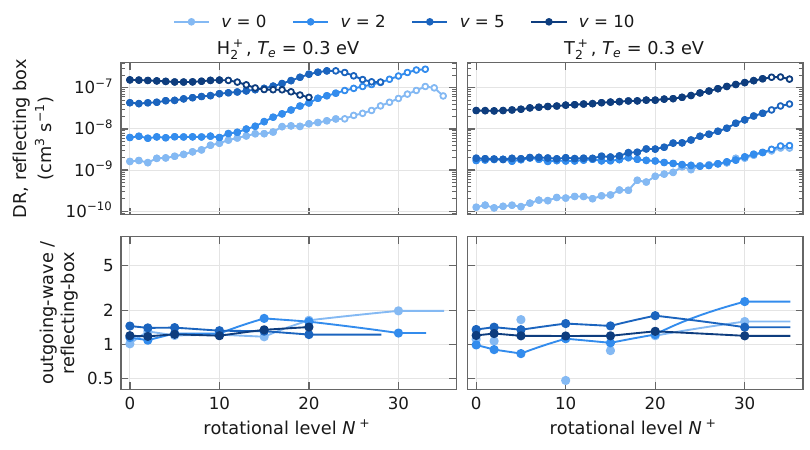}
\caption{Dependence on the rotational level $N^+$ at the electron temperature $T_e=0.3$~eV for the vibrational levels $v=0$, 2, 5 and 10 of H$_2^+$ and T$_2^+$. Upper row: DR of the reflecting-box model; open symbols: values not converged on the energy grid or truncated in the total angular momentum (section~\ref{sec:numerics}). Lower row: ratio of the outgoing-wave to the reflecting-box model; symbols: the nodes ($N=0$, 2, 5, 10, 15, 20 and 30), where the ratio is computed; lines: the factor interpolated between the nodes.}
\label{fig:nplus}
\end{figure}

For the excited levels, the same $v$ means a different vibrational energy in each ion. We therefore compare the three homonuclear ions at equal vibrational energy, measured from $v=0$ of each ion. Their values come closer up to 2.6~eV: at $T_e=1$~eV the largest DR of the three is 3.0--3.7 times the smallest at vibrational energies of 0.4--1.0~eV, 1.1--3.0 times at 1.0--2.0~eV and 1.01--1.21 times at 2.0--2.6~eV. Above 2.6~eV, towards the highest level of H$_2^+$ (2.647~eV), the ratio rises again, to 1.7 at 2.63~eV and 4.1 at 2.645~eV, with H$_2^+$ the smallest.
\paragraph{Dependence on the vibrational and rotational level.}\label{sec:levels} Figure~\ref{fig:levels} shows the rate coefficients of each vibrational level of the six ions for the rotational level $N^+=0$. At $T_e=1$~eV the DR is smallest for $v=0$ and largest at $v=9$ (H$_2^+$) to $v=15$ (T$_2^+$), 148 times the value of $v=0$ for H$_2^+$ and 1670 times for T$_2^+$; at the highest level it is 0.9--3.2\% of the maximum. The composite DE increases with $v$ at all $T_e$, to $8\times10^{4}$ to $7\times10^{5}$ times the value of $v=0$ at 1~eV, with one exception: the highest level of DT$^+$, whose DE is indicative (section~\ref{sec:recde}), lies below the level next to it ($1.7\times10^{5}$ against $2.1\times10^{5}$ times $v=0$). Figure~\ref{fig:nplus} shows the dependence on the rotational level for four vibrational levels of H$_2^+$ and T$_2^+$ at $T_e=0.3$~eV. From $N^+=0$ to $N^+=20$ the DR of $v=0$, 2 and 5 of H$_2^+$ rises by factors of 8.2, 6.9 and 4.9, and that of $v=10$ falls to 0.38 times. The lower panels show the factor of the outgoing-wave model, for single levels an indication only (section~\ref{sec:twomodels}).
\subsection{Vibrationally hot ions}\label{sec:fc}
\begin{figure}[t]
\centering\includegraphics[width=0.92\textwidth]{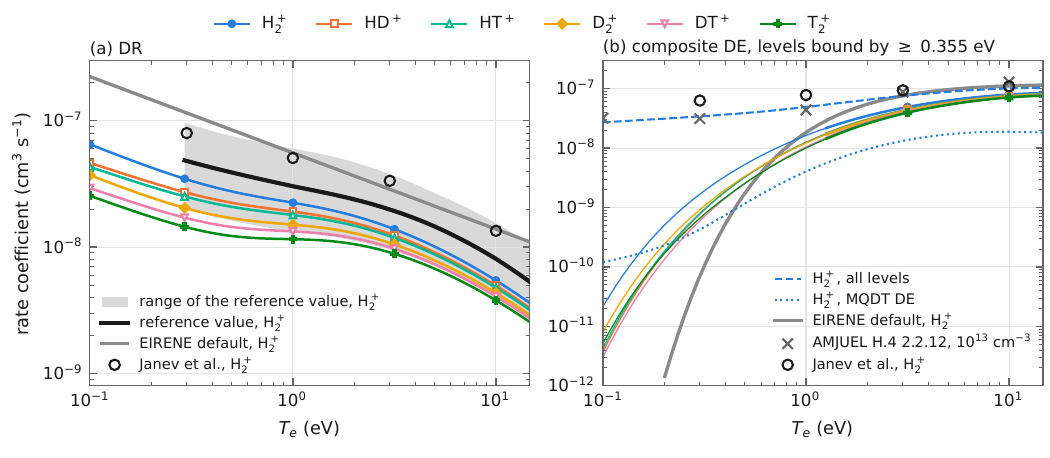}
\caption{Franck--Condon-averaged rate coefficients of the six ions ($N^+=0$; DR below 1.1~eV collision energy frame-transformed for the homonuclear ions, filled symbols, and rotationally adiabatic for the heteronuclear ions, open symbols). (a) DR at formation: the reflecting-box model (lines with symbols); the reference value of H$_2^+$ (geometric mean of the two groups of experiments, thick black line) with its range (grey band); EIRENE default (grey line) and Janev et al.\ (circles; Maxwellian average of their equation (185)) for H$_2^+$. (b) Composite DE averaged over the levels bound by at least 0.355~eV (H$_2^+$: $v\le12$): lines with symbols from 1.26~eV; thin lines below it, where a shift of the cut to 0.30 or 0.40~eV changes the average of at least one ion by more than a factor of 1.2 and the differences between the ions, at 0.1 and 0.3~eV also their order, are a product of the cut and not an isotope effect (section~\ref{sec:recde}). For H$_2^+$ also the average over all levels (dashed; not converged at $T_e\le1$~eV with respect to the upper end of the vibrational ladder, section~\ref{sec:recde}) and the MQDT DE (dotted); EIRENE default (grey line; the fit HYDHEL H.2 2.2.12, drawn from its lower limit of 0.2~eV), AMJUEL H.4 2.2.12 at the electron density $n_e=10^{13}$~cm$^{-3}$ (crosses; an effective rate that also contains the ionization of the excited atoms from DR) and Janev et al.\ (circles) for H$_2^+$.}
\label{fig:fc}
\end{figure}

Table~\ref{tab:fc} gives the averages over the Franck--Condon distribution from the ground state $\mathrm{X}\,{}^1\Sigma_g^+(v=0)$ of the neutral molecule, appropriate for ions formed by electron-impact ionization~\cite{Janev2003}, and figure~\ref{fig:fc} shows them with the rate coefficients that are hard-coded in the EIRENE code as the defaults of these reactions~\cite{HYDHEL,EIRENEmanual} (the EIRENE default in what follows) and the data of Janev et al.~\cite{Janev2003}. The table and the figure are for $N^+=0$; the data also contain the averages over a Boltzmann population of $N^+\le35$ at $T_{rot}=300$--3000~K. The Franck--Condon-averaged DR rate coefficient of the model is lower than the data of Janev et al.\ (1.7--2.5 times for the Franck--Condon population) and than the EIRENE default (2.01--3.5 times; both over $T_e=0.1$--14.68~eV). The two groups of experiments with which it is compared are described first.

\paragraph{Hot-beam storage-ring data.}\label{sec:astrid}
Andersen et al.\ measured absolute DR and DE at ASTRID for a hot H$_2^+$ beam~\cite{Andersen1997}. Its population was not measured; in what follows, the populations compatible with the beam are the Franck--Condon population or that of von Busch and Dunn~\cite{vonBuschDunn1972}, truncated at $v_{max}=7$--12 or not, with $T_{rot}=500$--3000~K. Averaged over the Franck--Condon population and $T_{rot}=1500$~K, our DR is 1.19--1.40 times the measurement at $T_e=0.3$--10~eV (1.20--1.40 with the population truncated at $v\le12$, for which the DE of this beam is compared in section~\ref{sec:valsum}), and 0.63--1.62 for the other populations compatible with the beam; the larger values belong to $T_{rot}=3000$~K, not to the truncation. $G(T_e)$ denotes the largest of these ratios (Maxwellian averages of the model and of the data as published, both within the measured range, 0.31--17.3~eV). A rescaling to the later three-ring HD$^+$($v=0$) scale would lower the measurement, while below about 4.5~eV the model exceeds the DE of the same beam by a factor similar to that of its DR, and above it the DR shows no such excess (section~\ref{sec:valsum}); we use the measurement as published, and the range of the reference value below does not contain a hot-beam scale lowered by the rescaling.

\paragraph{Older beam data.} The cross section recommended by Janev et al.\ (equation~(185) of their report~\cite{Janev2003}; below, the recommended fit of Janev et al.) follows inclined- and merged-beam measurements with assumed populations~\cite{PeartDolder1974,Auerbach1977,Mitchell1993}, which these authors take as known at about 0.01--3~eV. Above this range, their report describes it as an average of Takagi's $v$-resolved cross sections~\cite{Takagi2002} (up to 11~eV) over an assumed population, normalized to the measurements at about 1~eV and below. This description does not account for the Gaussian term of the equation, which gives a peak at 4.5--8~eV: there the equation is 2.1--5.2 times the Franck--Condon average of Takagi's cross sections (1.5--1.9 times at 1--3~eV; without the term 1.2--1.4 times at 3--10~eV) and 3.8--6.9 times the hot beam (2.1--4.2 times below 4.1~eV; below unity from 11~eV, 0.41 at 17.3~eV). Neither of the two has this peak, nor has the average of the $v$-resolved fits of the same report (their equation~(186)) over its populations, which is 0.54--0.60 times the recommended fit at 6--7~eV. The coefficients are those printed, and the curve of the report shows the peak. Of the Maxwellian average of this cross section, $k_{older}$, 6, 43 and 68\% come from collision energies above 3~eV at $T_e=1$, 3 and 10~eV, and without the term $k_{older}$ is 2, 21 and 35\% smaller. $F(T_e)$ denotes the ratio of $k_{older}$ to the model for the population of von Busch and Dunn ($N^+=0$). At $T_e\ge3$~eV, therefore, $k_{older}$, the factor $F$ and the reference value below are indicative: they rest in large part on this peak and, above 10~eV, on the extrapolation of the fit, and the factor between $k_{older}$ and $k_{ring}$, the rate coefficient of the hot beam (below), is there not one between two measurements. Our averages lie, in the median, 1.5--2.4 times below the data of Peart and Dolder. There are thus two discrepancies: between the two groups of experiments, and between MQDT calculations, which share Tennyson's data and $K_{bu}$, and the older beam data.

\paragraph{Reference value.}\label{sec:rec}\label{sec:eval} For orientation we also give a reference value, the geometric mean of the two groups of experiments, $k_{ref}=(k_{older}k_{ring})^{1/2}$ (table~\ref{tab:fc}). It is not a recommended value: it is the midpoint of two groups of experiments that disagree. Nothing fixes their relative weight, and we give them equal weight. Here $k_{older}$ is the Maxwellian average of the recommended fit of Janev et al.\ (previous paragraph), and $k_{ring}$ is the hot beam as published, taken as our Franck--Condon average for $T_{rot}=1500$~K divided by its ratio to the measurement; each is the value for the population of its own experiment, and with both transferred to $N^+=0$ the mean would differ by $-0.1$ to $+3.9$\% ($+0.4$ to $+2.7$\% with $F$ computed at each temperature; in the data $F$ is interpolated in $\ln T_e$ between its values at 0.3, 1, 3 and 10~eV, which changes it and the upper end of the range by $-5$ to $+3$\%). $k_{ref}$ is 1.35--1.42 times our Franck--Condon average for $N^+=0$ at $T_e=0.3$--1~eV and up to 1.48 times at 10~eV. The Gaussian term of the recommended fit of Janev et al., which makes its peak at 4.5--8~eV, changes $k_{ref}$ by only 1\% at 0.3--1~eV; without this term $k_{ref}$ would be 1.76 and $0.65\times10^{-8}$~cm$^3$~s$^{-1}$ at 3 and 10~eV, inside its range, $F$ would be 2.63, 2.08 and 1.72 at 1, 3 and 10~eV, and $k_{older}/k_{ring}$ 1.8--2.9. This offset measures the uncertainty of the absolute scale of the model, which uses neither group; no independent comparison favours one of them for hot ions. In addition, the $v$-resolved data of Janev et al., which carry the older-beam scale to every level, exceed the storage-ring results for $v=0$ at 1~eV by a factor of about 28, an independent doubt on that scale.

The ends of the range of the reference value are the two experiments transferred to the Franck--Condon population at $N^+=0$ with the model. The lower end is the model divided by $G(T_e)$. The upper end is the model times $F(T_e)$ (table~\ref{tab:fc}) and times a factor for the resonances above 18~eV that the model lacks, which rises from 1 at 5~eV to 1.07 at 10~eV and 1.11 at 14.68~eV (an estimate). $G$ and $F$ are those of the reflecting-box model. The range is thus built around this model, not around $k_{ref}$: the model lies inside it by construction, which is no evidence for the model, and with the extreme transfer factors of each experiment the range reaches below $k_{ring}$ and above $k_{older}$ (table~\ref{tab:fc}). Outside the measured range of the hot beam (0.31--17.3~eV) $k_{ring}$ follows the model: of the Maxwellian average of the model (Franck--Condon population, $N^+=0$) 34\% comes from collision energies inside this range at $T_e=0.3$~eV, and 78, 93 and 95\% at 1, 3 and 10~eV. $k_{ring}$ and the reference value at 0.3~eV are therefore indicative, and below 0.3~eV, where the hot beam was not measured, no reference value is given.

\paragraph{Comparison of the model with the two groups.} For vibrationally hot H$_2^+$ our DR, taken for the Franck--Condon population at $T_{rot}=1500$~K, is larger than that of the hot beam and smaller than that of the older beam data; the variants of the inputs change this average by factors of 0.87--1.33 at $T_e=0.3$, 1 and 3~eV, and none reaches either group. At 10~eV its ratio to the hot beam, 1.19, is within the $\pm20$\% of the absolute scale of that measurement; over the populations compatible with the hot beam (defined above) the ratio to it is 0.63--1.61, 0.85--1.62, 1.02--1.49 and 1.04--1.29 at 0.3, 1, 3 and 10~eV: the agreement is undecided while the population is unknown. As cross sections the older data lie 1.7--4.4 times above the hot beam at 0.33--4~eV (points of Peart and Dolder; the ratios above 3.5 are at 0.33--0.65~eV, where the hot beam is interpolated between its points at 0.31 and 0.66~eV; at 0.31~eV the line of Auerbach et al.\ and the recommended fit of Janev et al.\ are 3.7 and 4.2 times the hot beam); as Maxwellian rate coefficients ($k_{older}$ and $k_{ring}$) they differ by a factor of 2.8--2.9 at $T_e=0.3$--1~eV, the measure that we quote elsewhere in this paper (2.7--2.9 up to 10~eV, where the older group rests on a peak of its fit that no measurement shows).
\begin{table}
\caption{DR rate coefficients (cm$^3$~s$^{-1}$) averaged over the Franck--Condon distribution from $\mathrm{X}\,{}^1\Sigma_g^+(v=0)$. Upper part: the reflecting-box model, rotational level $N^+=0$ (below 1.1~eV collision energy H$_2^+$, D$_2^+$ and T$_2^+$ frame-transformed, HD$^+$, HT$^+$ and DT$^+$ rotationally adiabatic); for H$_2^+$ the frame transformation with outgoing waves gives 1.27 and 1.26 times the reflecting-box value at $T_e=0.1$ and 0.3~eV (mean over the levels weighted with the Franck--Condon population and the rate coefficients; total angular momenta $N\le3$) (section~\ref{sec:twomodels}). Middle part: the two groups of experiments for H$_2^+$ as Maxwellian rate coefficients ($k_{older}$, cross section recommended from the older beam data; $k_{ring}$, vibrationally hot beam of a storage ring), the EIRENE default, the model for the populations of the experiments (vBD: population of von Busch and Dunn~\cite{vonBuschDunn1972}, $N^+=0$) and the factors of section~\ref{sec:fc}, $G$ (the largest ratio of the model to the hot beam over the populations compatible with it, rounded upwards to one decimal) and $F$ ($k_{older}$ divided by the row vBD). Lower part: the reference value $k_{ref}=(k_{older}k_{ring})^{1/2}$ of H$_2^+$ (section~\ref{sec:eval}; used for the other ions as it is), the same value times the model ratio of D$_2^+$ and T$_2^+$ to H$_2^+$ (two points inside the isotope band, not its ends), and the ranges of the reference value for each group of ions (sections~\ref{sec:eval} and~\ref{sec:uncert}; ends rounded outwards). n.d.: not determined; the lowest temperatures with a reference value are 0.293~eV (H$_2^+$), 0.501~eV (D$_2^+$, T$_2^+$) and 1.0~eV (HD$^+$, HT$^+$, DT$^+$). Values in parentheses are indicative: $k_{ring}$ and $k_{ref}$ at 0.3~eV, and $k_{older}$, $F$ and $k_{ref}$ at 3 and 10~eV (section~\ref{sec:eval}). The values at 0.3 and 3~eV are interpolated in $\log T_e$.}
\label{tab:fc}\label{tab:summary}
\centering\footnotesize\setlength{\tabcolsep}{4pt}
\begin{tabular}{lcccc}
\toprule
$T_e$ (eV) & 0.3 & 1 & 3 & 10\\
\midrule
H$_2^+$ & $3.43\times10^{-8}$ & $2.24\times10^{-8}$ & $1.43\times10^{-8}$ & $5.44\times10^{-9}$\\
HD$^+$ & $2.69\times10^{-8}$ & $1.91\times10^{-8}$ & $1.27\times10^{-8}$ & $4.95\times10^{-9}$\\
HT$^+$ & $2.49\times10^{-8}$ & $1.79\times10^{-8}$ & $1.22\times10^{-8}$ & $4.77\times10^{-9}$\\
D$_2^+$ & $2.02\times10^{-8}$ & $1.51\times10^{-8}$ & $1.08\times10^{-8}$ & $4.33\times10^{-9}$\\
DT$^+$ & $1.69\times10^{-8}$ & $1.33\times10^{-8}$ & $9.96\times10^{-9}$ & $4.07\times10^{-9}$\\
T$_2^+$ & $1.43\times10^{-8}$ & $1.15\times10^{-8}$ & $9.08\times10^{-9}$ & $3.79\times10^{-9}$\\
\midrule
H$_2^+$, older beams, $k_{older}$$^b$ & $7.97\times10^{-8}$ & $5.07\times10^{-8}$ & ($3.34\times10^{-8}$) & ($1.34\times10^{-8}$)\\
H$_2^+$, hot beam, $k_{ring}$$^c$ & ($2.89\times10^{-8}$) & $1.81\times10^{-8}$ & $1.17\times10^{-8}$ & $4.84\times10^{-9}$\\
H$_2^+$, EIRENE default$^a$ & $1.15\times10^{-7}$ & $5.57\times10^{-8}$ & $2.87\times10^{-8}$ & $1.39\times10^{-8}$\\
H$_2^+$, this work, vBD & $2.87\times10^{-8}$ & $1.89\times10^{-8}$ & $1.27\times10^{-8}$ & $5.08\times10^{-9}$\\
H$_2^+$, this work, $T_{rot}=1500$~K & $3.90\times10^{-8}$ & $2.53\times10^{-8}$ & $1.56\times10^{-8}$ & $5.76\times10^{-9}$\\
Factor $G$ & 1.7 & 1.7 & 1.5 & 1.3\\
Factor $F$ & 2.78 & 2.68 & (2.64) & (2.65)\\
\midrule
Reference value $k_{ref}$, H$_2^+$ & ($4.80\times10^{-8}$) & $3.03\times10^{-8}$ & ($1.98\times10^{-8}$) & ($8.07\times10^{-9}$)\\
$k_{ref}$ $\times$ model ratio, D$_2^+$ & n.d. & $2.03\times10^{-8}$ & ($1.50\times10^{-8}$) & ($6.43\times10^{-9}$)\\
$k_{ref}$ $\times$ model ratio, T$_2^+$ & n.d. & $1.56\times10^{-8}$ & ($1.26\times10^{-8}$) & ($5.62\times10^{-9}$)\\
Range of $k_{ref}$ of H$_2^+$, for H$_2^+$$^d$ & $\times$0.42--1.99 & $\times$0.43--1.99 & $\times$0.48--1.91 & $\times$0.51--2.1$^{\ddagger}$\\
Range of $k_{ref}$ of H$_2^+$, for D$_2^+$, T$_2^+$$^d$ & n.d. & $\times$0.14--1.99 & $\times$0.19--1.91 & $\times$0.22--2.1$^{\ddagger}$\\
Range of $k_{ref}$ of H$_2^+$, for HD$^+$, HT$^+$, DT$^+$$^d$ & n.d. & $\times$0.16--1.99 & $\times$0.20--1.93 & $\times$0.24--2.1$^{\ddagger}$\\
\bottomrule
\end{tabular}

\smallskip\raggedright\footnotesize
$^a$ The rate coefficient hard-coded in the EIRENE source as the default of reaction 2.2.14 (version 1.2.0), a two-parameter fit that is also stored as AMJUEL H.2 2.2.14~\cite{HYDHEL,AMJUEL}; the default of the DE is the fit HYDHEL H.2 2.2.12. A simulation may use other data, for example the density-dependent effective rates AMJUEL H.4 2.2.14 and 2.2.12. $^b$ Maxwellian averages of equation (185) of~\cite{Janev2003} with its Gaussian term $0.133\exp[-0.35(E-6.05)^2]$ ($E$ in eV; a peak at 4.5--8~eV that neither the hot beam nor the calculation named as its source shows; without it the averages would be 2, 21 and 35\% smaller at 1, 3 and 10~eV, section~\ref{sec:fc}), computed by us (integrated to 90~eV; the fit is given for 0.01--10~eV, and 4.2\% of the rate at 10~eV and 5.7\% at 14.68~eV come from collision energies above 10~eV). $^c$ The row `this work, $T_{rot}=1500$~K' divided by the ratio of the model to the data of~\cite{Andersen1997} as published. $^d$ Factors on $k_{ref}$ of H$_2^+$ (the row `Reference value') for all ions, not on the rows `$k_{ref}$ $\times$ model ratio'; a row for several ions is their envelope (lower ends: T$_2^+$ and DT$^+$; upper end of the heteronuclear ions: HD$^+$); the ends of each ion are given in the data. $\ddagger$ Envelope over 10--14.68~eV, with the missing resonances above 18~eV.
\end{table}
\subsection{Isotope dependence of the Franck--Condon averages}\label{sec:fciso}
This section asks whether the Franck--Condon-averaged DR rises or falls with the mass of the ion. We first give the result of the model and its tests and then compare it with two external results. The model and the external results disagree, so that the direction of the dependence is not determined.

In the model the DR of T$_2^+$ is 0.42 times that of H$_2^+$ at $T_e=0.3$~eV and 0.70 at 10~eV (table~\ref{tab:fc}). Table~\ref{tab:isotests} collects the tests of this dependence. All variants of the model keep the single-partial-wave, energy-independent treatment of the strong coupling. In runs with fictitious reduced masses between those of the homonuclear ions, at $T_e=1$~eV, the Franck--Condon average falls monotonically with the mass; its value at each interior mass lies within 1.2\% of the interpolation, linear in the logarithms, between the neighbouring masses, and the three heteronuclear ions lie within 2.3\% of the homonuclear sequence at their masses. All points of this sequence, the six ions included, are rotationally adiabatic calculations made in the same way; the rate coefficients of the homonuclear ions in the data tables come from the frame transformation below 1.1~eV and are not the points of the sequence. Outside the model, we solved the nuclear motion on the complex potential of the lowest dissociative state of six symmetries exactly (local complex potential with the curves and couplings of the model), with the width kept or set to zero where the state lies below the ion curve and cannot autoionize at fixed nuclei. In neither convention is the DR of a heavier ion larger than that of H$_2^+$ for any of the six states; both share the curves and the widths of the model, including the extrapolated widths of element (a) of section~\ref{sec:weak}, so that this is not a test of these inputs.
\begin{table}[tb]
\caption{Tests of the mass dependence of the Franck--Condon-averaged DR. Upper part: factors by which the tests change the ratio T$_2^+$/H$_2^+$ of the model; elements (a)--(c): the Q1 widths and the quantum defects at large $R$ and the reflection at the box wall (section~\ref{sec:weak}); the local complex potential replaces the ratio of each of six symmetries by that of its lowest state. Lower part: external results relative to the model; in (i) the measured ratio of the cross sections is divided by the ratio of the Franck--Condon-averaged rate coefficients of D$_2^+$ and H$_2^+$ ($N^+=0$) at the temperatures of the last column.}
\label{tab:isotests}
\centering\footnotesize\setlength{\tabcolsep}{4pt}
\begin{tabular}{p{0.62\textwidth}cc}
\toprule
Quantity & Value & $T_e$ (eV)\\
\midrule
Model variants, T$_2^+$/H$_2^+$ & $\times$0.94--1.06 & 1--10\\
Large-$R$ elements (a)--(c), T$_2^+$/H$_2^+$ & $\times$0.90--1.05 & 0.1--0.3\\
Local complex potential, width along the whole coupling$^a$ & $\times$0.64--0.68 & 0.3--3\\
Local complex potential, zero width below the ion curve$^a$ & $\times$0.92--1.47 & 0.3--3\\
Classical survival for ${}^1\Sigma_g^+$ and ${}^3\Pi_g$, the same two conventions & $\times$0.66--0.72; 0.80--0.83 & 0.3--3\\
\midrule
(i) Measured D$_2^+$/H$_2^+$ = 1.4 near 1~eV~\cite{PeartDolder1973}, over the model ratio & 1.98--2.22 & 0.63--1.47\\
(ii) Takagi's MQDT~\cite{Takagi2002}, D$_2^+$/H$_2^+$ = 0.9--1.2, over the model ratio & 1.3--2.0 & 0.5--1\\
\bottomrule
\end{tabular}

\smallskip\raggedright\footnotesize
$^a$ The six states carry 77--86\% of the Franck--Condon average of H$_2^+$.
\end{table}

Two external results bear on the ratio (table~\ref{tab:isotests}). (i) Peart and Dolder found the D$_2^+$ cross section 1.4 times that of H$_2^+$ near 1~eV~\cite{PeartDolder1973}, with assumed populations. (ii) Takagi's MQDT, a two-step method with Tennyson's resonance data and the same $K_{bu}$, gives a Franck--Condon-weighted D$_2^+$/H$_2^+$ of 0.9--1.2 at 0.5--1~eV, without the decrease with mass of our model. Neither Takagi's processing, nor the stated input, nor any of our variants reproduces Takagi's ratio, so that the disagreement of the two calculations is open. It is not confined to the isotope ratio: for H$_2^+$ itself the medians over 0.5--5~eV of the ratio of our $v$-resolved DR to Takagi's are 0.28 for $v=0$, 0.65--0.99 for $v=1$--4 and 1.03--1.28 for $v=5$--15; the cause is not identified. Takagi's calculation differs from ours in the method as well: it omits the coupling through the $R$ dependence of the quantum defect, treats the states other than $(2p\sigma_u)^2\,{}^1\Sigma_g^+$ to first order and includes six symmetries~\cite{Takagi2002}; whether these differences cause the disagreement is not established. The independent experimental evidence is thus the single ratio (i). For $v=0$ the DR cross sections of Stroe and Fifirig for H$_2^+$, D$_2^+$ and T$_2^+$ above 2~eV~\cite{Stroe2009} are smaller for the heavier ions. The MQDT calculations for the low levels of H$_2^+$, HD$^+$ and D$_2^+$~\cite{EpeeEpee2016,Motapon2014,EpeeEpee2022} do not give the Franck--Condon-averaged ratio, which needs all vibrational levels, and are not used here.

Neither the model nor the external results determine the isotope ratios of the Franck--Condon averages, and we attach to them the band $\times1/1.6$ to $\times3$ at $0.5\le T_e\le4$~eV for D$_2^+$, where the comparisons lie. At 4--10~eV and for the other ions there is no external result to compare with, and we use the same band there; below 0.5~eV the upper end is not determined. The lower end is set by the larger of two deviations of table~\ref{tab:isotests}, that of the model variants and that of the alternative treatments of the survival (weighted); the upper end is not calculated: we chose it so that it lies above the two external results (i) and (ii). The band reaches further upwards than any sensitivity that we computed (0.64--1.47 with the local complex potential; table~\ref{tab:isotests}), because the two external results are given more weight than our own tests. The reference value is therefore given in two versions, the H$_2^+$ value used as it is and the same value times the model ratio (table~\ref{tab:fc}). These are two points inside the band, not its ends; the isotope uncertainty of the reference value is in the range rows of table~\ref{tab:fc}.

\subsection{Composite DE}\label{sec:recde}
The composite DE adds to the resonant DE of the MQDT the direct excitation from an R-matrix calculation ($l\le6$) and a two-state close-coupling calculation ($l>6$), corrected for the motion of the nuclei. It uses no CCC result as input, but the CCC results for $v\ge3$ at 10--30~eV were used to choose between constructions of the direct part, so that the agreement there is not an independent test. The composite DE agrees with the CCC DE within 13\% for every level with $v\ge3$ at 10--30~eV; for $v\le2$ it is 0.85--0.97 times CCC at 20--30~eV and 1.02--1.18 times at 10--15~eV, except for $v=0$ at 10~eV, below the vertical threshold of the direct excitation (1.5--2.1 times), and its Franck--Condon averages are 0.80--0.94 times those of CCC at 40--90~eV. At $T_e\le1$~eV the Franck--Condon averages of the DE depend on where the vibrational ladder is cut and are not to be used to compare the ions. The average over all levels rests there on the few highest levels and is not a converged quantity: for H$_2^+$ the levels $v\ge13$, 1.4\% of the population, carry 67\% of it at $T_e=1$~eV and 95\% at 0.3~eV, and the two highest levels, $v=17$ and 18 (bound by 19 and 2.9~meV), alone carry 76\% at 0.1~eV. At $T_e\le1$~eV the main average is therefore that over the levels bound by at least 0.355~eV (H$_2^+$: $v\le12$; figure~\ref{fig:fc}(b)); the average over all levels is the value at the moment of formation only. The cut is the binding energy of $v=12$ of H$_2^+$, 0.3556~eV, and in the other ions the nearest levels lie 0.006--0.017~eV below it (HD$^+$, HT$^+$, DT$^+$) or 0.008--0.013~eV above it (D$_2^+$, T$_2^+$), so that the truncated average is set by the energy of the cut: with the cut at 0.30~eV the averages of HD$^+$, HT$^+$, DT$^+$ and T$_2^+$ would be 4.5, 4.2, 3.0 and 2.6 times larger at $T_e=0.1$~eV (1.19, 1.17, 1.10 and 1.08 times at 1~eV), and with the cut at 0.40~eV those of H$_2^+$, D$_2^+$ and T$_2^+$ 0.18, 0.30 and 0.39 times as large (0.80, 0.89 and 0.93 at 1~eV). Below about 1.3~eV the differences between the ions in this average are therefore a product of the cut and not an isotope effect. The average carries no range; where the highest levels matter the data tables are to be used. The excitation into the bound levels of the outer well of the upper state, a bound--bound transition, is counted as DE. For the heteronuclear ions the DE of the uppermost level, bound by less than the difference of the two dissociation limits, is indicative; it carries 18, 26 and 7\% (HD$^+$, HT$^+$ and DT$^+$) of the all-level average at 0.1~eV. Two data sets of EIRENE give opposite ratios, and neither is the same quantity as our average: at 0.3~eV the average over $v\le12$ of H$_2^+$ is 24 times the EIRENE default, the fit HYDHEL H.2 2.2.12 for $v=0$--9 with a lower limit of 0.2~eV~\cite{HYDHEL}, and 0.053 times the effective rate AMJUEL H.4 2.2.12 at $n_e=10^{13}$~cm$^{-3}$~\cite{AMJUEL} (0.036--0.091 times at $10^{14}$--$10^{12}$~cm$^{-3}$), which also contains the ionization of the excited atoms from DR; at 1~eV the two ratios are 0.89 and 0.37.

\subsection{Summary of the comparisons with experiment}\label{sec:valsum}
Table~\ref{tab:validation} collects the main comparisons with experiment and marks those that depend on our model choices. In these comparisons the absolute DR of vibrationally excited ions is tested only by the hot-beam and the older beam data, which disagree with each other, and the mass dependence of the DR disagrees with the one measured ratio (Peart and Dolder) and with the one other calculation of the Franck--Condon averages (Takagi). The dependence of the DR on $v$ is tested by the state-selective HD$^+$ data of Amitay et al.~\cite{Amitay1998,Amitay1999}, which the model reproduces at 3--11~eV, where its DR of $v=1$ and $v=2+3$ relative to $v=0$ is 0.97--1.08 and 0.89--0.96 times theirs (error bars 10\% and 30\%). Their data near zero collision energy are not compared, because the DR of single levels of the heteronuclear ions is only indicative at low temperature. The DR of stored H$_2^+$ measured by van der Zande et al.\ as a function of the storage time~\cite{vanderZande1996} is not compared: the vibrational population of the beam during storage is not known, so that the measured rates cannot be assigned to levels. The comparisons of the DE are better only in part: the composite DE for the Franck--Condon population truncated at $v\le12$, as the DE threshold of the beam indicates, is 1.23--1.72 times the hot beam (1.62--3.16 without the truncation). The DR of this beam does not show the same factor: at the points of its DR at 1.8--17.3~eV the model is 0.59--1.66 times the measurement (median 0.98; 1.32--1.66 below 4.5~eV and 0.59--1.11 above), so that DR and DE exceed the measurement by a common factor only below 4.5~eV, and only the scale-free fraction DE/(DE$+$DR) of the hot beam agrees; the MQDT DE of HD$^+$($v=0$) agrees at 5--11~eV and falls below the measurement above. \notcompared{} Earlier crossed-beam measurements of the dissociation of H$_2^+$ by electrons~\cite{DunnVanZyl1967,Dance1967,PeartDolder1971,PeartDolder1972a,PeartDolder1972b,YousifMitchell1995} have not been compared with the composite DE. The DR of Waffeu Tamo et al.~\cite{WaffeuTamo2011} and the rotational cooling of Shafir et al.~\cite{Shafir2009} for HD$^+$($v=0$) at meV energies are not compared with the data tables. The storage-ring and beam data of the comparisons, like $K_{bu}$, were read from the published figures, except the rate coefficients of Zhaunerchyk et al., which are those of their table; no other numerical data of the original authors were used.
\begin{table}[tb]
\caption{Main comparisons with experiment (and, where marked, with a calculation, H25~\cite{Hassaine2025}). Ratios are model/data. Indep.\ tells whether the comparison is a test of the model. Y: the choices that were made after a comparison with data or with another calculation (table~\ref{tab:status}) change the compared quantity by at most 5\%; P: they change it by more (largest change in parentheses), so that it is only partly a test; --: at least one of these choices was not varied on its own for this quantity (in parentheses the largest change over those that were); where two marks are given they refer to the first and to the further quantities of the row. The mark does not measure the sensitivity to the inputs fixed beforehand: the coupling $K_{bu}$ to the $2p\sigma_u$-core continua, read from a figure, changes the MQDT DE of HD$^+$($v=0$) by up to 29\% when scaled by 0.8 or 1.2. Agrees: ratio within 25\% of unity (partly: in part of the range); this threshold is our choice, and with the stated experimental uncertainties as threshold only DE/(DE+DR) of the hot beam agrees (A97: absolute scale $\pm20$\%, our reading of the figures 10\%; PD: $\pm10$\% for each ion; H25 is a calculation). $\Delta N=+2$, rotational excitation by two quanta; hot and cold beam, H$_2^+$ without and with photodissociation of $v\ge2$; $\sigma$, cross section; rate coeff., Maxwellian rate coefficient; FC, Franck--Condon; A97~\cite{Andersen1997}; PD~\cite{PeartDolder1973}; L94~\cite{Larsson1994}. }
\label{tab:validation}
\centering\scriptsize
\setlength{\tabcolsep}{3pt}\begin{tabular}{p{0.17\textwidth}p{0.05\textwidth}p{0.12\textwidth}p{0.32\textwidth}>{\raggedright\arraybackslash}p{0.15\textwidth}p{0.07\textwidth}}
\toprule
Quantity & Ion & Range & Model/data & Indep. & Agrees\\
\midrule
DE $v=0$, $\sigma$ & HD$^+$ & 5--27~eV & MQDT 0.87--0.92 at 5--11~eV (A97), 0.62--0.68 at 11--16~eV and 0.35--0.45 at 16--27~eV & P (6\%) & partly\\
DR cold beam (nominal $v=0$, 1), $\sigma$, medians & H$_2^+$ & 0.1--30~eV & 0.20--0.57; median 1 at 0.3--3~eV with 12\% hot ions (A97) & P (54\%) & no\\
DE cold beam (nominal $v=0$, 1), $\sigma$ & H$_2^+$ & 3--8~eV & MQDT 0.23--0.54; with 15\% hot ions 0.41--0.66 (A97) & Y & no\\
$\Delta N=+2$; DR $v=0$, 1, 2 rot.\ avg. & H$_2^+$, HD$^+$ & 0.10--0.34~eV & 1.25--1.32; 0.72--1.03, 0.59--0.79 and 0.81--1.13 (H25); HD$^+$ 0.40--0.46, 0.98--1.53 and 1.39--1.46 & -- (58\%) & partly\\
DR, FC population, $T_{rot}=1500$~K, hot beam & H$_2^+$ & 0.3--10~eV ($T_e$); 1.8--17.3~eV ($\sigma$) & rate coeff.\ 1.19--1.40, truncated at $v\le12$ 1.20--1.40; $\sigma$ at the points of the beam 0.59--1.65, truncated 0.59--1.66 (A97) & P (31\%) & partly\\
Comp.\ DE, the same populations, $\sigma$ & H$_2^+$ & 1.8--19~eV & truncated at $v\le12$ 1.23--1.72; untruncated 1.62--3.16 (A97) & Y & no\\
DE/(DE+DR), hot beam & H$_2^+$ & 2--9~eV & comp.\ 1.00--1.07; upper end 1.00--1.08 (A97) & P (12\%) & yes\\
Vib.\ exc.\ $0\to1$, rate coeff. & H$_2^+$ & 0.10--0.34~eV & 1.6--4.7 (H25) & P (14\%) & no\\
D$_2^+$/H$_2^+$ & D$_2^+$ & $\sim$1~eV & 0.65--0.69 vs.\ 1.4 (PD); variants of the inputs $\times$1.00--1.03 (the seven computed for D$_2^+$) & Y & no\\
DR shape & D$_2^+$ & 3--9~eV & maximum at 4--5~eV not reproduced (L94) & P (27\%) & no\\
\bottomrule
\end{tabular}

\end{table}

\section{Uncertainty}\label{sec:uncert}
The components fall into four classes: (1) the absolute scale of the DR of vibrationally excited ions, from the two groups of experiments ($1/G$ to $F$ around the model, with the factor for the missing resonances above 18~eV; section~\ref{sec:eval}); (2) the isotope dependence (section~\ref{sec:fciso}); (3) variants within the model, including the large-$R$ elements of section~\ref{sec:weak} and the difference between the two models (the Franck--Condon averages of the DR of the two models differ by $\times$1.08--1.32, an estimate that may be too large, section~\ref{sec:twomodels}; combined with (a), (b) and the box radius, rotationally adiabatic test calculations give $\times$0.90--2.08), the construction of the composite DE and its highest levels (the second-order blocks through the $2p\sigma_u$-core continua that the model omits are smaller than these components where they were evaluated, for $N^+=0$ of H$_2^+$), and the rotationally adiabatic treatment of the heteronuclear ions (section~\ref{sec:rot}); (4) numerical errors (energy grid, box), to which the deficit of the levels $N^+=33$--35 from the truncation in $N$ (estimated in section~\ref{sec:numerics}) is added as a one-sided component. They are envelopes of computed variants and of comparisons with experiment or other calculations; where neither bounds a quantity, we estimated the range; they are ranges, not confidence intervals. One rule combines them: classes resting on independent evidence are multiplied with their extreme factors, and a class is not applied where another already contains it. Table~\ref{tab:fc} gives the ends of the ranges of the reference value that follow from this rule, divided by $k_{ref}$. The range of the Franck--Condon-averaged composite DE is class 3: $\times$0.56--1.17, 0.70--1.08, 0.80--1.09 and 0.85--1.42 at $T_e=0.3$, 1, 3 and 10--14.68~eV. The highest one or two levels of each ion, which the box omits, are not in it, and for levels bound by a few meV no part of the construction has been compared with an experiment or another calculation: this range is the spread of our variants, not a bound. It does not contain the difference from the measurements either (section~\ref{sec:valsum}): for H$_2^+$ the composite DE lies above both measurements in the median (1.63 times the hot beam and 1.34 times the data of Abdellahi El Ghazaly et al.), while for HD$^+$($v=0$) it is 0.89--1.30 times the measured one. As Maxwellian averages over the measured points the hot beam is 0.62 and 0.65 times the model for the population truncated at $v\le12$ at $T_e=3$ and 10~eV, below the lower ends 0.80 and 0.85 of the range (further below for the untruncated population). The level-resolved model values have no range of this kind; table~\ref{tab:use} gives the spread of the model variants for single levels.

\section{Using the data}\label{sec:guide}\label{sec:limits}
This section is for the users of the data. It gives the value to use for each quantity, then the uncertainty of single levels at low temperature, and finally the points to note in applications.

Table~\ref{tab:use} gives the value to use for each quantity and what is known of its error, and table~\ref{tab:status} the status of the other elements of the data. In the data \scopeshort.

At $T_e\le1$~eV, the range of molecule-activated recombination, every single level is indicative only: the level-resolved DR has not been validated level by level. The low-temperature DR of the lowest levels is set by a few resonances near threshold and depends on details of the model: the switching radius and the course of the $(2p\sigma_u)^2$ curve, the quantum defect of ${}^1\Sigma_g^+$, the Q1 widths at large $R$, the basis of the frame transformation and the box radius. In the rotationally adiabatic calculation the variants of the inputs change the Franck--Condon average of H$_2^+$ at $T_e=0.1$--1~eV by factors from 0.87 (end of the Q1 couplings) to 1.41 (continuation of $\mu_d$), and the DR of single levels $v=0$--3 at 0.1~eV by factors from 0.45 (switching radius $3.6~a_0$) to 1.47 (constant Q1 widths), and down to 0.36 when the $(2p\sigma_u)^2$ curve is raised by 0.1~eV together with this switching radius. The largest change of the average, 41\%, comes from one variant alone, the linear continuation of $\mu_d$ to $6~a_0$; without it the averages change by at most 18\%. The same variant gives the largest change of a single level $v\le8$ at 0.1--1~eV by one input, a factor of 2.4 ($v=5$ at 0.1~eV). The DR of $v=0$ of T$_2^+$ is less certain than these factors for H$_2^+$ say: without our R-matrix values of the $(2p\sigma_u)^2$ state it falls at 0.1 and 0.3~eV by a factor of about 7.

In the frame transformation, for $N^+=0$ of H$_2^+$ ($v=0$--2, $T_e=0.1$--0.3~eV), it changes by factors of 1.01--1.23 when the frame transformation keeps the bound levels alone, by factors of 0.991--1.006 when it holds twice as many box functions ($n_{\rm box}=200$), and by 1.01--1.12 with the other choice of the Q1 widths at large $R$ (changed in the partial waves $N=1$ and 2 only). Over the 22 variants of the frame-transformed calculation, among them the larger box together with a shift of all quantum defects, the DR of $v=0$--2 at $T_e=0.1$~eV changes by factors of 0.76--1.36 and that of $v=0$ by 0.79--1.36; the largest changes of the levels $v=0$--3 of H$_2^+$ at this temperature, factors of 2.2 with one input changed and 2.8 with two, belong to the rotationally adiabatic calculation. The change of $v=0$ depends also on the kind of calculation: with the switching radius $3.6~a_0$ in place of $3.4~a_0$ its DR at 0.1~eV is 1.27 times as large in the frame transformation and 0.45 times in the rotationally adiabatic calculation ($N=0$). In the reflecting-box model these rate coefficients depend, in addition, on the box radius: those of H$_2^+$ change by factors of 0.91--1.18 between the radius of $20~a_0$ and 26 or $32~a_0$ (changed in the partial waves $N\le3$ or fewer; for $v=0$ and 1 at 0.1~eV, integrated up to a total energy of 0.6~eV above $v=0$, factors of 0.84--1.20 for D$_2^+$ and 1.00--1.32 for T$_2^+$).
\begin{table}[tb]
\caption{Values to use. $v$, vibrational level; large-$R$ elements: the Q1 widths and the quantum defects at large $R$ and the reflection at the box wall (section~\ref{sec:weak}). The errors are spreads of model variants and ratios to other results, not confidence intervals.}
\label{tab:use}
\centering\scriptsize\setlength{\tabcolsep}{3pt}
\begin{tabular}{p{0.21\textwidth}p{0.08\textwidth}p{0.20\textwidth}p{0.44\textwidth}}
\toprule
Quantity & $T_e$ (eV) & Value to use & Error\\
\midrule
DR, single levels & 1--14.68 & DR, reflecting-box model & absolute scale not validated for vibrationally excited ions\\
 & 0.1--1 & the same, indicative & levels $v\le6$: $\times$0.65--5.29 with the large-$R$ elements (multiplied within each level and temperature); levels $v\le8$: $\times$0.36--1.74 (H$_2^+$) and $\times$0.14--2.87 (T$_2^+$) with the other inputs varied one at a time, or two together\\
DR of HD$^+$, HT$^+$, DT$^+$ & 0.1--1 & the same, indicative & in addition the missing frame transformation: single levels $\times$0.35--4.26 at 0.1~eV and $\times$0.63--1.51 at 1~eV, Franck--Condon averages $\times$1.14--1.22 and $\times$1.02 (section~\ref{sec:rot})\\
DR, average at formation & 0.3--14.68 & average of the DR, reflecting-box model; for orientation the reference value & range of the reference value (table~\ref{tab:fc}); not given below 0.5~eV for D$_2^+$ and T$_2^+$ and below 1~eV for the heteronuclear ions\\
DE, single levels & 0.1--14.68 & composite DE & 1.23--1.72 times the hot beam of H$_2^+$; spread of the variants of the average in section~\ref{sec:uncert}\\
Vibrational transitions & $\le1$ & those with detailed balance imposed, indicative & $0\to1$ of H$_2^+$ 1.6--4.7 times the calculation of Hassaine et al.\ (table~\ref{tab:validation}); not to be used above 1~eV\\
Rotational transitions, homonuclear ions & $\le0.5$ & rotational transitions & $\Delta N=+2$ of H$_2^+$ 1.25--1.32 times that calculation; lower bounds above 0.5~eV\\
\bottomrule
\end{tabular}
\end{table}
\begin{table}[tb]
\caption{Status of the elements of the data: computed, taken from the literature, chosen after a comparison with data, set by the author, or not determined.}
\label{tab:status}
\centering\scriptsize\setlength{\tabcolsep}{3pt}
\begin{tabular}{p{0.40\textwidth}p{0.55\textwidth}}
\toprule
Element & Status\\
\midrule
Level-resolved DR and DE, both models; Franck--Condon averages of the DR, reflecting-box model & computed (section~\ref{sec:theory})\\
Energies and widths of the resonances, quantum defects; coupling $K_{bu}$ to the $2p\sigma_u$-core continua & literature~\cite{Tennyson1996,Takagi2002} ($K_{bu}$ read from a figure), with our R-matrix and Feshbach results (section~\ref{sec:input})\\
Switching radius $3.4~a_0$; width and energy shift of the $(2p\sigma_u)^2$ state beyond $2.4~a_0$; $\Delta$ and ${}^3\Sigma_g^+$ symmetries; second-order term and R-matrix widths of the Q2 states (converging to the $2p\pi_u$ core) and the distance of $8~a_0$ at which their couplings end; gerade/ungerade mixing of the heteronuclear ions; transfer of the products from the principal quantum number $n$ to $n+1$ & chosen or added after comparisons with the HD$^+$($v=0$) storage-ring data\\
Which of the two models is closer to the truth & not determined; data without a model name: reflecting box; outgoing-wave model: a sensitivity test, computed at the nodes only and possibly an overestimate; usable for averages over the levels, not as a correction of single levels (section~\ref{sec:twomodels}); the interval between the two is not an uncertainty range\\
DE of levels near the top of the centrifugal well (the highest $v$ of $N^+\ge14$, every level of $N^+\ge32$ of H$_2^+$) & contains the excitation to quasi-bound levels behind the centrifugal barrier, counted as DE whatever their lifetime (item 7 of section~\ref{sec:guide})\\
Rotational averages ($T_{rot}=300$--3000~K) & Boltzmann averages of the level-resolved values over $N^+\le35$; the numbered tables of this article are for $N^+=0$\\
Reference value $k_{ref}$ of the Franck--Condon DR and its range & not a recommended value: two groups of experiments as published, given equal weight; range: both transferred with the model, extremes over the compatible populations (section~\ref{sec:eval})\\
Isotope band & lower end: computed variants and alternative treatments; upper end, and its use at 4--10~eV and for the other ions: set by the author (section~\ref{sec:fciso})\\
Reference value below 0.3~eV (0.5~eV for D$_2^+$, T$_2^+$; 1~eV for HD$^+$, HT$^+$, DT$^+$); outgoing-wave model, some entries of $v=0$ of D$_2^+$, DT$^+$, T$_2^+$ between the nodes at low $T_e$ & not determined (no value given)\\
Levels $N^+\ge1$ not on the cell-averaged grid ($T_e\le1$~eV; homonuclear ions: the levels outside the set computed on the cell-averaged grid, which for H$_2^+$ ends at $N^+=23$ and does not hold the highest $v$ of the lower $N^+$) & given; not converged on the energy grid (section~\ref{sec:numerics})\\
Levels $N^+=33$--35 of the homonuclear ions whose runs end at $N=35$ (all $T_e$) & given; truncated in $N$: too low, $N^+=35$ a lower bound only (estimates in section~\ref{sec:numerics})\\
Levels $N^+=0$ with thresholds above 0.6~eV ($T_e\le1$~eV) & given; on the point grid, without cell averages\\
All levels of HD$^+$, HT$^+$ and DT$^+$ (all $T_e$) & given; without the frame transformation: rotationally adiabatic at all collision energies (table~\ref{tab:use})\\
Rotational transitions of HD$^+$, HT$^+$ and DT$^+$ with $\Delta N^+=\pm2$ (all $T_e$) & given; Coulomb--Born part only, not to be used; interpolation between the homonuclear ions in the cases that were tested (section~\ref{sec:rot}); $\Delta N^+=\pm1$: Coulomb--Born part, a lower bound\\
Single points of the DR cross sections above 25~eV & sensitive to the energies of the Q2 resonances: to be used as averages over the collision energy\\
\bottomrule
\end{tabular}
\end{table}
\par The following points should be noted when the data are used. Points 1 and 2 concern the meaning of the Franck--Condon averages and the ions to which they apply, point 3 the models that follow the single levels, points 4 and 5 the comparison between the ions, point 6 the range of temperature and the processes that are not included, point 7 the DE, and point 8 the comparison with the default data of the EIRENE code.
\begin{enumerate}
\item Meaning of the Franck--Condon averages. The averaged DR (of the reflecting-box model, and the reference value) and the averaged composite DE are averages over the levels just after the formation of the ion by electron-impact ionization of X$(v=0)$, for $N^+=0$. This is approximately what beam experiments with ions from an electron-impact source measure (section~\ref{sec:fc}); it is not an effective rate coefficient of a plasma, in which the levels with large rate coefficients are destroyed first and transitions between the levels and other formation paths change the distribution. The steady-state DR rate coefficient of the ions, $k_{ss}=\sum_vn_vk_{DR,v}/\sum_vn_v$ with the Franck--Condon weights $w_v$ and the steady-state populations $n_v\propto w_v/(k_{DR,v}+k_{DE,v})$, is 0.15--0.22 times the Franck--Condon average of the model for H$_2^+$ and 0.082--0.13 times for D$_2^+$ and T$_2^+$ over $T_e=0.3$--1~eV, below the lower end of the range of table~\ref{tab:fc}; and the probability that an ion ends by DR, $P_{DR}=\sum_vw_vk_{DR,v}/(k_{DR,v}+k_{DE,v})$, is underestimated by the averages at $T_e=0.3$, 1, 3 and 10~eV.
\item Ions formed by charge exchange. Ions formed by charge exchange between protons and vibrationally excited molecules have another distribution, to which the averages do not apply. Charge exchange is not a Franck--Condon transition, so that the averages for ionization from X$(v=1)$ and X$(v=2)$ show only how strongly the average depends on the distribution. The dependence is not monotonic.
\item Models that follow the levels. A plasma model that follows the levels, such as the collisional--radiative model of the companion paper~\cite{Paper2}, uses the level-resolved values of the reflecting-box model, at $T_e\le1$~eV indicative only, and the transitions between levels, which compete with the DR in such a model, within the limits of table~\ref{tab:use}. The outgoing-wave values of single levels are not an alternative input: only their averages show the sensitivity to the closed continuum (section~\ref{sec:twomodels}); the numerical limits are listed in table~\ref{tab:status}. The absolute scale of the level-resolved values is not validated: the reference value lies 1.34--1.48 times above their Franck--Condon average for H$_2^+$ and, used as it is, 2.1--3.2 times above that of T$_2^+$ (at $T_e\ge0.5$~eV). We give no factor to rescale single levels, since the experiments carry no information on the $v$ dependence.
\item Heteronuclear ions. Their calculation is rotationally adiabatic, and the uncertainty of their low-temperature DR is in table~\ref{tab:use}. The Franck--Condon-averaged DR of DT$^+$ is 0.93--1.00 times the interpolation in the logarithm of the reduced mass between D$_2^+$ and T$_2^+$ (HD$^+$ and HT$^+$, between H$_2^+$ and D$_2^+$: 0.90--1.00 and 0.92--1.01; $T_e=0.1$--14.68~eV), and the rotational averages, where given, 1.00--1.01 times it; single levels cannot be interpolated between ions, and the Franck--Condon-averaged composite DE at $T_e\le1$~eV does not follow the interpolation (for HD$^+$, HT$^+$ and DT$^+$ the all-level average is down to 0.78, 0.75 and 0.87 times it and the average over the levels bound by at least 0.355~eV down to 0.26, 0.35 and 0.46 times, all at 0.1~eV; 0.94--1.00 and 0.88--0.99 at $T_e>1$~eV; the average over the bound levels follows the energy of the cut, section~\ref{sec:recde}).
\item Isotope effects. The model ratios (of the averages or of the level-resolved data) are the result of the model, and the measured ratio and Takagi's calculation do not support them (section~\ref{sec:fciso}); for $v=0$ they change by large factors over the model variants (section~\ref{sec:iso}). The ratios of the model values of different ions should therefore not be used as isotope scaling factors, nor quoted as evidence for the sign of the isotope dependence; the same holds for the rows `$k_{ref}$ $\times$ model ratio' of table~\ref{tab:fc}. For the tritium-bearing ions the level-resolved model values have not been compared with any measurement.
\item Range of temperature and processes not included. The rate coefficients end at $T_e=14.68$~eV: the cross sections end at 90~eV and lack the resonances above 18~eV, so that the DR is already too low at 10--15~eV (section~\ref{sec:uncert}); they should not be extrapolated to higher temperatures. The DE does not contain dissociative ionization, which a plasma model has to add as a separate reaction, and the formation of ion pairs~\cite{PeartDolder1975} is not separated from the DR.
\item The composite DE. Where one DE is needed from the record, it is the composite DE: the MQDT DE alone lacks the direct excitation, and the ends of the construction are not an uncertainty range. Excitation to the quasi-bound levels behind the centrifugal barrier is counted as DE without regard to their lifetime. For H$_2^+$ at $T_e=0.1$--1~eV this can be more than one tenth of the destruction rate, by the upper way of counting, for 14--26 of the 421 levels, those of highest rotation; a model that follows such ions has to decide whether these levels count as destroyed.
\item The EIRENE default. The EIRENE default lies above the range of H$_2^+$ at 0.3~eV (2.4 times the reference value) and up to 0.74~eV, the temperatures of molecule-activated recombination, inside it from 0.79 to 13.6~eV (the two pairs of numbers are neighbouring temperatures of the data), and above it again at 14.68~eV; with the upper end built without the Gaussian term it would lie above the range from 3.7~eV. The effect on MAR is determined by a collisional--radiative model that includes the DE and the distribution over the levels; it is not evaluated here.
\end{enumerate}
\section{Conclusions}
The results are the DR and DE rate coefficients of the rovibrational levels of the six hydrogen molecular ions as model values, with the limits of section~\ref{sec:guide}; at $T_e\le1$~eV single levels are indicative only, and the homonuclear and the heteronuclear ions are not treated alike. The isotope dependence of the Franck--Condon-averaged DR is a trend within the model and, for these averages, has no external support: the one measured ratio, with assumed populations, goes in the opposite direction, and Takagi's MQDT, a similar method with the same resonance data, gives a ratio near unity; the disagreement between the two calculations is unresolved. Outgoing waves for the closed nuclear continuum, a sensitivity test computed at seven rotational levels and, at $T_e\le1$~eV, transferred from rotationally adiabatic calculations, change the Franck--Condon averages of the six ions by factors of 1.08--1.32 at $T_e=0.1$--10~eV, less than either end of the range of the reference value. The storage-ring data for HD$^+$($v=0$) do not decide between the two models: in the intervals between 1.25 and 6~eV the reflecting-box model of the data tables is 0.49--0.75 times the mean of the three rings and the outgoing-wave model 1.07--1.28 times. The agreement with them is not an independent validation, since the switching radius, beyond which the coupling of the lowest doubly excited state is set to zero, was chosen after a comparison with them, and it does not test the frame transformation, which the data tables of the heteronuclear ions do not contain. The absolute DR for vibrationally excited ions is not validated by the comparisons made here: the model lies between the storage-ring data and the rate coefficient of the cross section recommended from the older beam data, which is 2.8--2.9 times that of the storage-ring data at $T_e=0.3$--1~eV. The model is 1.19--1.40 times the hot beam for the Franck--Condon population at the rotational temperature $T_{rot}=1500$~K and 0.63--1.62 times over the populations compatible with that beam, so that the agreement is undecided. The geometric mean of the two groups, given as a reference and not as a recommended value of the Franck--Condon-averaged DR at formation, is 1.35--1.42 times the model for H$_2^+$ at $T_e=0.3$--1~eV. The composite DE agrees with the CCC results within 13\% for $v\ge3$ at 10--30~eV, and less closely for the lower levels and above 30~eV, a comparison that is not independent (section~\ref{sec:recde}). It is 1.23--1.72 times the DE measured for the hot beam (population truncated at $v\le12$), a difference that its range does not contain. \notcomparedconcl{}

The steps that remain are (1) a comparison with the superelastic rate coefficients of~\cite{Krohn2000}; (2) a comparison with the $v$-selective DR data on a converged energy grid; (3) $v$-selective DE data for $v\ge1$; (4) a measurement of D$_2^+$ and H$_2^+$ in the same storage ring with determined populations; (5) a calculation of the mass dependence beyond the local and single-partial-wave approximations; (6) the recomputation of the remaining rotational levels $N^+\ge1$ with total angular momenta $N\le38$, and of the levels $N^+=0$ with thresholds above 0.6~eV, with averages over the cells of the energy grid; and (7) a frame transformation for the heteronuclear ions that includes the gerade/ungerade mixing also in the nuclear continuum and is verified.

\section*{Data availability}
{\sloppy The data and code are deposited at Zenodo~\cite{ZenodoPaper1} (\url{https://doi.org/10.5281/zenodo.23607433}, a reserved DOI, which becomes active when the record is made public). The record will be made public on acceptance of this article. Attached to the arXiv version of this article are, as ancillary files, the tables of the rate coefficients of the DR, the composite DE and the MQDT DE of all bound levels with $N^+=0$ of the six ions at $T_e=0.1$--14.68~eV, the averages over the Franck--Condon population with the reference value and its range, and the components of the uncertainty ranges. The names of the files and of the quantities in them are given at the head of the ancillary files and in the README of the data. The cross sections for all $N^+$ and the R-matrix calculations are separate files of the record. The cross sections for $N^+\ge1$ of the homonuclear ions are those of the 0.25~meV point grid: for the levels computed on the cell-averaged grid they do not reproduce the data tables, which are their Maxwellian averages times ratios that the record also gives (0.72--3.27 at $T_e=0.1$~eV). Further files give the DR and MQDT DE cross sections of all levels averaged over energy bins (1~meV wide up to 3.6~eV), whose Maxwellian averages reproduce the data tables within 0.13\% (DR) and 0.007\% (MQDT DE; test with 4159 levels of the six ions). For $N^+=0$ the Maxwellian averages of the deposited cross sections are the data tables (DR and MQDT DE; vibrational transitions within 1.0\%). Above 1.1~eV collision energy and up to a total energy of 3.4~eV, the cross sections of $N^+=0$ of the homonuclear ions are interpolated linearly from the coarser grid of section~\ref{sec:numerics} onto the 0.25~meV points, and marked as interpolated. For a comparison of the six ions in one treatment the rate files of the homonuclear ions also hold the rotationally adiabatic DR and composite DE for $N^+=0$. The record further holds the digitized experimental data, the inputs and the code with a guide to reproducing the results.\par}

\section*{Acknowledgements}
{\sloppy This work was supported by the JST Moonshot R\&D Program, Japan, Grant Number JPMJMS24A3, and by the NIFS Collaborative Research Program (NIFS25KSPT009, NIFS24KIPT013 and NIFS22KIGS002).\par}

\section*{Declaration of generative AI and AI-assisted technologies}
During the preparation of this work the author used Claude Code (Anthropic) to assist with code development, data analysis (including the digitization of published figures), checks of the literature and of the numerical values, internal review of the drafts, and the structuring and English-language editing of the manuscript. The author reviewed and edited all code, results and text as needed and takes full responsibility for the content of the article.

\section*{Conflict of interest}
The author declares no conflict of interest.

{\footnotesize\setlength{\bibsep}{0pt plus 0.3pt}
\bibliographystyle{iopart-num}
\bibliography{refs}}
\end{document}